\documentclass[%
 reprint,
superscriptaddress,
amsmath,amssymb,
aps,
pre,
longbibliography
]{revtex4-2}

\usepackage{bm}
\usepackage{outlines} 
\usepackage{cancel} 
\usepackage{graphicx}
\usepackage{amsmath,amssymb}
\usepackage[breaklinks=true]{hyperref}
\usepackage[normalem]{ulem}
\usepackage{siunitx} 

\newcommand{\bd}[1]{\boldsymbol{#1}} 

\newcommand{\bdh}[1]{\bd{\hat{\mathrm{#1}}}} 
\newcommand{\bdv}[1]{\bd{\mathrm{#1}}} 
\newcommand{\pdv}[2] {\frac{\partial #1}{\partial #2}}

\newcommand{\n}{\bm{\hat{\mathrm{n}}}}
\newcommand{\vor}{\mathbf{\Omega}}

\newcommand{\Q}{\mathcal{Q}}
\newcommand{\PP}{\mathcal{P}}

\usepackage{xcolor}

\definecolor{darkgreen}{rgb}{0,0.4,0.0}

\begin{document}

\title{ Hall effect in bacterial chemotaxis}

\author{Fabián Rodríguez-León}
\affiliation{Departamento de F\'\i sica, FCFM, Universidad de Chile, Santiago, Chile}

\author{Manuel Mayo}
\affiliation{
F\'\i sica Te\'orica, Universidad de Sevilla, Apartado de Correos 1065, E-41080 Sevilla, Spain}

\author{Rodrigo Soto}%
\affiliation{Departamento de F\'\i sica, FCFM, Universidad de Chile, Santiago, Chile}

\date{\today}

\begin{abstract}
Elucidating how bacteria follow chemotactic signals in confined environments remains a central objective in physics and biophysics, with broad applications ranging from preventing bacterial contamination in medical catheters to designing drug deliveries for targeted therapies, predicting bacterial
transport in porous media, and guiding environmental bioremediation.
Under confinement, bacteria are subject to shear flows or circular motion close to interfaces, producing the rotation of the bacterial director as they swim, hindering their capacity to follow the chemotactic signals. Furthermore, as chemotaxis presents an intrinsic temporal delay, rotations can give rise to reverse chemotaxis, with bacteria ending up moving against the signals.
By using a kinetic theory approach, it is shown that due to the coupling of the induced rotation with the memory time of chemotaxis, transversal chemotactic and diffusive fluxes appear besides the usual ones considered in the Keller--Segel description, analog to the Hall effect in electromagnetism. The six transport coefficients are obtained in terms of the microscopic model, obtaining that indeed the chemotactic mobility can be negative for large angular velocities.
The relevant case of transport in a Poiseuille flow is analyzed in detail and Green--Kubo expressions are provided to compute the transport coefficients from bacterial trajectories.
\end{abstract}

\maketitle

\section{Introduction}
Among all chemotactic self-propelled particles \cite{Bechinger2016}, flagellated bacteria serve as the model organism for studying chemotaxis. These bacteria provide relatively simple, well-controlled systems whose ability to sense and move along chemical or ligand gradients (attractants or repellents) has been extensively characterized \cite{BergBrown1972,Berg2004,SourjikWingreen2012,tu2008modeling,tu2013quantitative,keegstra2026spontaneous}. Much of what is known about the chemotaxis of flagellated species concerns their exploration strategy: a \textit{run-and-tumble} (R\&T) motion in which cells alternate between straight swimming \textit{runs} (facilitated by counterclockwise flagellar rotation), resulting in a roughly constant speed, and random reorientation events known as \textit{tumbles} (triggered by clockwise rotation) \cite{Powers2002,Rossi2021Hydrodynamics}. 

By modulating the tumbling rate, bacteria bias their motion up or down chemical gradients and thereby perform chemotaxis.  
Unlike larger microorganisms, the small body size of flagellated species such as \textit{Escherichia coli}, (approximately $\SI{2.5}{\micro\meter}$ in length and $\SI{0.8}{\micro\meter}$ in diameter) prevents spatial gradient sensing across their cell length from serving as a primary mechanism. While local concentration fluctuations may be registered by chemosensory protein assemblies, such spatial cues remain secondary to signal integration over time along their R\&T trajectory \cite{MacnabKoshland1972,BergPurcell1977}. Hence, the modulation of run times is implemented by a common cytosolic signaling cascade \cite{WadhamsArmitage2004,SourjikBerg2000} that, in response to the integrated changes in ligand concentration along the run, controls the level of phosphorylated CheY (CheY-P), which in turn binds the flagellar motor and promotes clockwise rotation, so that the drop in its intracellular concentration triggered by attractant binding releases the motor into counterclockwise rotation and lengthens the run. Single-cell measurements combining Förster resonance energy transfer (FRET) with simultaneous motor tracking confirm that the cytosolic CheY-P concentration and the rotational state of the motor follow one another closely in time \cite{Yamakoshi2026}. Crucially, the cascade combines near-perfect adaptation \cite{BarkaiLeibler1997} with an intrinsic response delay \cite{deGennes2004,figueroa20203d}, endowing the cell's motion with a memory of its recent chemical environment.

Under natural conditions, bacteria typically inhabit confined environments and are subjected to fluid flows, which give rise to shear. While passive particles subjected to shear undergo periodic rotations, for active particles such as flagellated bacteria the situation is somewhat different because, as the body rotates, the self-propulsion direction changes, resulting in a distinct swimming trajectory \cite{ZottlStark2012}. 
Since adaptation and the chemotactic response take a finite time, shear-induced rotation can hinder chemotaxis by introducing a phase lag between the temporal sensing of cytosolic signals and the corresponding modification of the tumble rate, which control the reorientation of the cell \cite{BearonPedley2000,LocseiPedley2009}. Consequently, in regions of high rotation rate, bacteria may end up swimming against, rather than along, the chemical gradient. Such high-rotation regions occur naturally near walls in confined environments, whether physiological (blood vessels), natural (porous soils), or artificial (microfluidic  devices), where shear flows are physically significant and have been shown experimentally to markedly hinder bacterial chemotaxis \cite{RusconiStocker2014,MarcosBacterialRheotaxis2012}. So far, existing models coupling rotation and chemotaxis generally treat the chemotactic response as instantaneous, or capture the delay through a single effective relaxation time, but do not resolve the underlying cytosolic signaling cascade or the fluctuations of its internal variables \cite{BearonPedley2000,LocseiPedley2009}. 

Besides shear-induced rotation, bacteria can also display rotation motion in quiescent fluids, when placed in contact with solid or liquid interfaces, with the sense of rotation (as seen from above) determined by the hydrodynamic properties of the surface. For example, \textit{E.\ coli} cells swim clockwise near solid surfaces, whereas at air-liquid interfaces both clockwise and counterclockwise rotation have been observed \cite{LaugaDiLuzio2006,Lemelle2010}. 
A relevant example in which both types of interfaces coexist is that of bacterial biofilms. In such crowded and structured environments, bacteria often experience an effective chirality, whether intrinsic to their own rotational swimming or extrinsic in origin, giving rise to phenomena reminiscent of a Hall effect in chiral active matter \cite{liebchenChiralActiveMatter2022}.

Here we study how rotation affects the chemotactic response by taking into account the time delay of the sensing process. For that, we consider a kinetic theory of bacterial chemotaxis~\cite{villa2023kinetic}, which in absence of rotation recently allowed us to derive the chemotactic and diffusion transport laws, which extend the classical Keller--Segel equations, in the short- and long-memory regimes by incorporating the complexity of the cytosolic signaling cascade and by accounting for fluctuations in the internal variables~\cite{MayoSoto1,MayoSoto2}.

When incorporating an induced rotation into the kinetic equation, we find for the transport laws that rotation couples to the memory-induced phase lag to generate a genuine transverse chemotactic current, a ``Hall chemotaxis'' effect, in addition to the expected (hindered) parallel response. This coupling gives rise to an explicit, memory-dependent threshold beyond which the parallel mobility changes sign, so that bacteria with moderate or long memory times, such as \textit{E.\ coli}, swim against the chemical gradient once the local vorticity exceeds this critical value. This threshold refines, in terms of measurable biochemical parameters, a reversal previously anticipated within phenomenological delayed-response models. Similarly, the diffusive transport also displays transverse fluxes. Both responses admit a compact geometrical reading in terms of Hall angles. The diffusive one reduces, for a chemotactically blind swimmer, to an exact analog of the Drude relation~\cite{AshcroftMermin1976}, which places the Hall analogy on a quantitative footing. Its chemotactic counterpart coincides with it in the memoryless limit and crosses a right angle precisely at the reversal threshold; being a ratio of transport coefficients, and is therefore accessible experimentally without calibrating either. Along the vorticity axis, the associated diffusion and mobility coefficients instead saturate to finite values, a signature of the interplay between tumbling and precession that has no counterpart in the absence of rotation. We further derive, via a Zwanzig--Mori projection of the kinetic equation, Green--Kubo expressions for all six transport coefficients; to our knowledge, this provides the first gradient-free estimator for the chemotactic Hall coefficients, allowing them to be extracted directly from unbiased trajectories in simulations or single-cell tracking experiments. Finally, we illustrate the practical relevance of these results for a bacterial suspension in a Poiseuille microchannel flow with realistic \textit{E.\ coli} parameters, where the coupling between vorticity and chemotaxis reshapes the density profile and current across the channel.

The rest of the paper is organized as follows. In Sec.~\ref{sec:model} we present the microscopic model and we write the kinetic equation including the rotation induced by the local vorticity. Section~\ref{sec:transport_eq} applies the Chapman--Enskog method to this kinetic equation, yielding the hydrodynamic equation for the bacterial density. This results in the bacterial flux~\eqref{eq.BacterialCurrent2}, which is the central contribution
of this article. Expressions for the transport coefficients are given explicitly in terms of the microscopic model. 
In Sec.~\ref{sec:greenkubo} we rederive these coefficients from a Zwanzig--Mori projection formalism and we discuss their microscopic interpretation. Section~\ref{sec:poisseulle} applies the theory to a bacterial suspension in a planar Poiseuille flow. Finally, Sec.~\ref{sec:discussion} summarizes our results and discusses possible implications.


\section{Microscopic model for chemotaxis}
\label{sec:model}

\subsection{Basal R\&T model and induced rotation}
Flagellated bacteria like \textit{E.\ coli} explore space by the alternation of run and tumble phases~\cite{Berg2004}. Here, we consider that at \textit{runs} bacteria move at a constant and fixed speed $V$ along a fixed director $\n$. With a rate $\nu$ bacteria perform tumbles, which we consider to be instantaneous events where the director changes to a new one, after which bacteria start a new run phase. The combination of R\&T motion produce at long times a diffusive motion with a diffusivity that scales as $D\sim V^2/\nu$~\cite{berg1993random}. Chemotaxis, described in the next subsection is achieved by modulating $\nu$ depending on the environment, generating a biased random walk toward (against) the chemical attractants (repellents). 

In presence of an angular velocity $\bdv{\Omega}$, during runs the director evolves as $\dot{\n} = \bdv{\Omega}\times\n$. Rotation, on the other hand, does not modify the tumbling processes as these are instantaneous events. 

\subsection{Chemotactic model}

In \textit{E.\ coli}, the accumulation of CheY-P affects the tumbling rate, whereas unphosphorylated CheY has negligible impact \cite{karmakar2021state}. CheY is phosphorylated via the autophosphorylation of the histidine kinase CheA. When CheA associates with a repellent-bound transmembrane receptor, its autophosphorylation rate increases significantly; however, this does not occur when it binds to an attractant-bound receptor \cite{stryer1995biochemistry}. These transmembrane receptors, also called methyl-accepting chemotaxis proteins (MCPs), mediate this process by undergoing conformational changes depending on the occupancy and methylation state of their receptor sites, directly modulating CheA activity \cite{szurmant2004diversity}.  Thus, when a chemorepellent binds to an MCP, it induces CheA autophosphorylation and a corresponding rise in concentration of CheY-P, whereas chemoattractants produce the opposite effect. Consequently, chemorepellent gradients increase the tumbling frequency by promoting clockwise flagellar rotation, whereas chemoattractant gradients induce counterclockwise rotation, promoting runs.

Far from being unique to \textit{E.\ coli}, such intracellular signaling cascades are universal across flagellated bacteria \cite{szurmant2004diversity}. These processes can be rationalized through sets of Langevin equations, which typically describe the activity of the histidine kinase CheA, the MCPs methylation level, and the CheY-P concentration relative to its equilibrium value \cite{Ito2015model, villa2023kinetic}. Within this framework, each process is characterized by its own timescale ($\tau_a$, $\tau_m$, and $\tau_y$, respectively) and fluctuations are accounted for via stochastic noise terms. 

When the biochemical pathway of chemotaxis is dominated by a single slow timescale $\tau$, associated with the methylation process ($\tau_{a}, \tau_{y} \ll \tau_{m}$), an adiabatic elimination of the fast degrees of freedom is feasible and the internal state can be modeled by a single stochastic variable $X$, proportional to the excess concentration of the CheY-P protein~\cite{villa2023kinetic}. 
It responds to changes in the ligand $l$ following a Langevin equation
\begin{align}\label{langevin_eq_general}
    \dot{X}=-\frac{A(X,l)+B(X,l) \dot{l}}{\tau}+\sqrt{\frac{2}{\tau}} \xi,
\end{align}
where $\dot l$ is the rate of change of the ligand concentration in the Lagrangian reference frame of the bacterium, given by the material derivative
\begin{align}
\dot l = V \bdh{n} \cdot \nabla l + \frac{\partial l}{\partial t},
\end{align}
which accounts for both the explicit temporal variations of the ligand and spatial gradients sampled through self-propulsion along the swimming direction. 
In Eq. \eqref{langevin_eq_general}, $\xi$ is a white noise with correlation $\langle \xi(t)\xi(t')\rangle=\delta(t-t')$, and $A$ and $B$ are dimensionless functions of order one. 

The key to chemotaxis is that the tumbling rate depends on $X$ as
\begin{align} \label{tumblingrate}
\nu=\nu_0 C(X),
\end{align}
where $\nu_0$ is a reference tumbling rate and $C$ is a dimensionless monotonous increasing function of $X$, normalized such that $C(0)=1$. 

For small fluctuations, the model functions can be expanded as $A_\text{lin}=X$,  $B_\text{lin}=b$ ($b>0$ for attractants and $b<0$ for repellents), and $C_\text{lin}=e^{\lambda X}$, resulting in the linear model analyzed in detail in Refs.~\cite{villa2023kinetic,MayoSoto1,MayoSoto2}. 
Hence, for a swimmer moving along a stationary  attractant gradient ($b>0$ and $\bdh{n} \cdot \nabla l>0$), $X$ evolves to negative values in a time scale $\tau$, meaning a smaller CheY-P concentrations compared to the equilibrium value, implying a decrease of the tumbling rate, that is, runs are longer. Complementary results are obtained when moving against the gradient or for repellents. 

For the general non-linear model, $X$ is normalized such that the small-$X$ expansion of $A$ and $B$ result in the linear model. The prefactor $\sqrt{2/\tau}$ in Eq.~\eqref{langevin_eq_general} is chosen such that in a stationary state of the linear model, $X$ follows a normal distribution of unit variance and average $-b\dot{l}$. 
For general $A$, $B$, and $C$, the chemotactic mobility depends on the reference value of the ligand concentration~\cite{MayoSoto1,MayoSoto2}, describing therefore the case of non perfectly adapted bacteria. The linear model on the contrary describes perfectly adapted bacteria.

\subsection{Kinetic equation}

To describe the bacterial response to spatio-temporal chemotactic signals in presence of rotation, we use a kinetic theory. We study the distribution function $f(\bdv{r}, \n, X, t)$, which gives the number of bacteria at position $\bdv{r}$, with director $\n$, and with internal variable $X$, at time $t$. It is normalized such that the bacterial density is
\begin{align}
\rho(\bdv{r}, t) = \int d{\n} \int d{X} f(\bdv{r}, \n, X, t)
\end{align}
and the bacterial current is given by
\begin{align} \label{eq.BacterialCurrent1}
\bdv{J}(\bdv{r}, t) = \int d{\n} \int d{X} V \bdh{n} f(\bdv{r}, \n, X, t).
\end{align}

The distribution function evolves in time by the motion of bacteria, the tumbling events, and changes in the concentration of the CheY-P protein as
\begin{multline} \label{eq.kineq}
\pdv{f}{t} + V \n \cdot \nabla f + \nabla_{\n}\cdot \left[(\bdv{\Omega} \times \n)f \right] = \\
\mathcal{T}[f] + \left( \mathcal{F}[f] + \frac{\dot l}{\tau} \pdv{\left(B f\right)}{X} \right).
\end{multline}
In the left-hand-side of the kinetic equation, the second term is the convective streaming associated to self-propulsion, while the third term accounts for the induced rotation.
The tumbling term $\mathcal{T}$ in the right-hand-side has the form of a gain-loss process,
\begin{align}
\mathcal{T}[f] &= \nu_{0} C(X) \left[ \int d{\n^{\prime}} w(\n^{\prime} \cdot \n) f(\bdv{r}, \n^{\prime}, X, t) - f \right],  \label{eq:tumbling}
\end{align}
where $w$ is the tumbling kernel which gives the probability for a director $\n^{\prime}$ to change into, $\n$. By isotropy, it is assumed that $w$ depends only the relative angle between the two directors and it is normalized as $\int d{\n} w(\n^{\prime} \cdot \n) = 1$, such as to conserve particles. 
The parenthesis in the right-hand-side of the kinetic equation incorporates a Fokker-Planck operator $\mathcal{F}$ associated to Eq.~\eqref{langevin_eq_general} for the free evolution of the concentration of the CheY-P protein 
\begin{align}
\mathcal{F}[f] &= \frac{1}{\tau} \left[\pdv{^2f}{X^2} + \pdv{(A f)}{X}\right] = \frac{1}{\tau} \widehat{\mathcal{F}}[f]
\label{eq:fokker-planck}
\end{align}
and the coupling of the ligand to the CheY-P protein.

In this article, we focus on the long-term dynamics of a bacterial suspension subject to a stationary, uniform ligand gradient. Under these conditions, it is sufficient to consider the density $\rho(\bdv{r}, t)$ as the sole relevant hydrodynamic field. The quasi slow field $\rho_X$ (corresponding to the first moment of CheY-P), considered previously in Refs.~\cite{MayoSoto1, MayoSoto2} is not relevant in this regime. 

While the kinetic theory is formulated for arbitrary spatial dimension $d$, we focus on the physically relevant cases $d = 2$ for the motion of bacteria near interfaces and $d = 3$ for the case of shear-induced rotation.

\section{Transport equation} 
\label{sec:transport_eq}
\subsection{Chapmann--Enskog method}
To obtain the bacterial flux $\mathbf{J}$, we apply  the Chapmann--Enskog method as in Refs.~\cite{MayoSoto1,MayoSoto2}, which gives also the associated transport coefficients in terms of the microscopic dynamics represented in Eq.~\eqref{eq.kineq}. For that, we assume that in the slow hydrodynamic scale, the density $\rho$ is the only relevant field and that the spatio-temporal dependence of $f$ is through $\rho$ in the form of a normal solution~\cite{cercignaniBoltzmannEquationIts2012,ferzigerMathematicalTheoryTransport1972,sotoKineticTheoryTransport2016}
\begin{align}
f(\bdv{r}, \n, X, t) = f(\n, X; \rho(\bdv{r}, t)).
\end{align}
To study the dynamics in the regime of small spatial gradients (hydrodynamic regime), we introduce a small bookkeeping parameter $\epsilon$, which is placed in front of the gradient terms resulting in the kinetic equation
\begin{align}
\pdv{f}{t} + \epsilon V \n \cdot \nabla f + \nabla_{\n}\cdot \left[(\bdv{\Omega} \times \n)f \right]
= \mathcal{L}_{0}[f] + \epsilon \frac{\dot l}{\tau} \pdv{\left(B f\right) }{X}, \label{eq:kinetic2} 
\end{align}
where $\mathcal{L}_{0}=\mathcal{T}+\mathcal{F}$ and we have put $\epsilon$ in the Lagrangian derivative of $l$ and considered that the vorticity effects induced by shear flow are present at every order. With this, we consider different timescales of the systems as $t_{0} = t$, $t_{1} = \epsilon t$, $t_{2} = \epsilon^{2} t$, \dots, which describe the system dynamics at the kinetic, reversible hydrodynamics, and the irreversible hydrodynamics regimes, respectively. Then, the distribution function is made to depend on these scales as $f = f(\n, X, \left[ \rho(\bdv{r}; t_{0}, t_{1}, \dots) \right])$ and, by the chain-rule, one obtains that
\begin{align}
\pdv{f}{t} \rightarrow \pdv{f}{t_{0}} + \epsilon \pdv{f}{t_{1}} + \epsilon^{2}\pdv{f}{t_{2}} + \cdots. \label{eq:timescales}
\end{align}

Finally, the distribution function is expanded in powers of $\epsilon$
\begin{align}
f = f^{(0)} + \epsilon f^{(1)} + \epsilon^{2} f^{(2)} + \dots ,
\label{eq:C-E}
\end{align}
where we demand that the $\epsilon^{0} = 1$ order reproduces the hydrodynamic field
\begin{align}
\int d{\n} \int d{X} f^{(k)} = \rho \delta_{0k}, \quad \forall k. 
\end{align}
Substitution of~\eqref{eq:C-E} and~\eqref{eq:timescales} into the kinetic equation~\eqref{eq:kinetic2} yields a hierarchy of equations, which are solved order by order in $\epsilon$. 

\subsection{Zeroth-order equation}
\label{sec:zeroth}

Considering the term of order zero for $\epsilon$ in Eq.~\eqref{eq:kinetic2} yields
\begin{align}
\pdv{f^{(0)}}{\rho} \pdv{\rho}{t_{0}} +  \nabla_{\n}\cdot \left[(\bdv{\Omega} \times \n) f^{(0)} \right]  = \mathcal{L}_{0}[f^{(0)}].
\end{align}
Integrating it over $\n$ and $X$, that is computing the density moment, results in 
\begin{align}
 \pdv{\rho}{t_{0}}  = 0, \label{eq:rhot0}
\end{align}
indicating that by particle conservation, the density does not evolve in the kinetic time scale. Note that, by use of the divergence theorem, the vorticity term gives a null contribution.
Inserting Eq.~\eqref{eq:rhot0} back into the kinetic equation gives a closed equation for $f^{(0)}$
\begin{align}
\mathcal{L}_{0}[f^{(0)}] = \nabla_{\n}\cdot \left[(\bdv{\Omega} \times \n) f^{(0)} \right],
\end{align}
whose solution is $f^{(0)}(\bdv{r}, \n, t) = \rho(\bdv{r}, t) \phi(X)$, where $\phi$ is the stationary solution of the Fokker--Planck operator,  $\mathcal{F}[\phi]=0$. For the linear case, $\phi(X)=e^{-X^2/2}/(\Omega_d \sqrt{2\pi})$, where $\Omega_2=2\pi$ and $\Omega_3=4\pi$ are the areas of a unit sphere in $d=2$ and 3 dimensions, respectively. Note that, at his order, the bacterial current $\bdv{J}$ vanishes identically.

\subsection{First-order equation}
\label{sec:first}
To first order, the kinetic equation reads
\begin{multline}
\pdv{f^{(1)}}{t_{0}} + \pdv{f^{(0)}}{t_{1}} + V\n \cdot \nabla_{\n} f^{(0)} + \nabla_{\n}\cdot \left[(\bdv{\Omega} \times \n) f^{(1)} \right]  =\\
\mathcal{L}_{0}[f^{(1)}] +\frac{\dot l}{\tau} \pdv{(B f^{(0)})}{X}. \label{eq:first-order}
\end{multline}
The first term vanishes in virtue of $f$ depending on time via $\rho$ and by Eq.~\eqref{eq:rhot0}. Computing the density moment of Eq.~\eqref{eq:first-order} gives
\begin{align}
 \pdv{\rho}{t_{1}} = 0 ,
\end{align}
where the different terms vanish by parity, because $f^{(0)}$ goes to zero for $X$ going to infinity, and by particle conservation in the tumbling operator. Substituting this result in Eq.~\eqref{eq:first-order} and calculating explicitly the terms that depends on $f^{(0)}$, one obtains the equation
\begin{align}
\mathcal{L}_{\Omega}[f^{(1)}] = V \n \cdot \left[ \nabla \rho + \frac{\rho}{\tau} E_{1}(X) \nabla l \right] \phi(X), \label{eq:first-order2}
\end{align}
where $\mathcal{L}_{\Omega} = \mathcal{L}_{0}[f^{(1)}] -\nabla_{\n}\cdot \left[(\bdv{\Omega} \times \n) f^{(1)} \right]$ and $E_{1}(X) = \left[ A(X) B(X) - \partial_{X} B(X) \right]$. We note that, unlike $\mathcal{L}_0$, which is isotropic since both the Fokker-Planck and tumbling operators commute with the rotation operator, $\mathcal{L}_{\Omega}$ is anisotropic as it depends explicitly on the direction given by $\bdv{\Omega}$. Hence, considering that $\bdv{\Omega}$ is a pseudovector, the general solution of Eq.~\eqref{eq:first-order2} has the form
\begin{multline} 
f^{(1)} =  \frac{V}{\nu_0} \n \cdot \biggl[   O(X)\nabla \rho + \frac{\rho Q(X)}{\tau} \nabla l  + \frac{P(X)}{\nu_0} \bdv{\Omega} \times \nabla \rho \\ + \frac{\rho R(X)}{\nu_0\tau}  \bdv{\Omega}  \times \nabla l  + \frac{S(X)}{\nu_{0}^{2}}  (\bdv{\Omega} \cdot \nabla \rho) \bdv{\Omega}  + \frac{\rho T(X)}{\nu_0^2\tau}   (\bdv{\Omega} \cdot \nabla l) \bdv{\Omega} \biggr]. \label{eq.ansatz}
\end{multline}
For the derivation of Eq.~\eqref{eq:first-order2} and hence Eq.~\eqref{eq.ansatz}, we considered an stationary ligand distribution $l \equiv l(\bdv{r})$ to simplify the analysis. If the time dependent ligand were included, only an additional scalar term of the form $(\rho M(X)/\hat{\tau}) \partial_t l$, with $M(X)$ an unknown function, would enter into $f^{(1)}$. This term gives a vanishing contribution to the bacterial flux being, therefore, irrelevant for the present analysis.

Substituting $f^{(1)}$ into Eq.~\eqref{eq:first-order2} and collecting terms of different symmetries gives for the unknowns $O(X), Q(X), P(X)$, $R(X)$, $S(X)$, and $T(X)$ the following system of equations
\begin{subequations}\label{eqs.linearset}
\begin{align}
& \mathcal{L}_0\left[\frac{V}{\nu_0} O(X) \n\right] - P(X) \frac{V\Omega^2}{\nu_{0}^2}\n = V \phi(X) \n, \\
& \mathcal{L}_0\left[\frac{V \rho}{\nu_0 \tau} Q(X) \n\right]- R(X)\frac{V\rho\Omega^2}{\nu_0^2\tau}  \n=\frac{V \rho}{\tau} E_1(X) \phi(X) \n, \\
& \mathcal{L}_0\left[\frac{V}{\nu_0^2}P(X) \n\right] + O(X) \frac{V}{\nu_{0}} \n=0, \\
& \mathcal{L}_0\left[\frac{V \rho}{\nu_0^2\tau} R(X) \n\right] +Q(X)  \frac{V \rho}{\nu_{0} \tau} 
\n=0, \\
& \mathcal{L}_{0} \left[\frac{V}{\nu_0^3} S(X) \n\right] + P(X)\frac{V}{\nu_0^2}\n  = 0,  \label{eqs.linearsete} \\
& \mathcal{L}_{0} \left[ \frac{V\rho}{\nu_0^3\tau} T(X) \n\right] + R(X)\frac{V\rho}{ \nu_0^2\tau}\n  = 0.  \label{eqs.linearsetf}
\end{align}
\end{subequations}
Because $\mathcal{L}_{0}$ is an isotropic operator, for any function $\xi(X)$ holds that $\mathcal{L}_{0} \left[ \xi \n \right] = \frac{\n}{\tau} \mathcal{L}^{\prime}_{0}\left[ \xi \right]$. The primed operator stands for $\mathcal{L}^{\prime}_{0} = \widehat{\mathcal{F}} - \nu_{0}\tau (1 - \alpha_{1}) C(X)$, where $\alpha_1 = \int d \n^{\prime} w(\n^{\prime}\cdot\bdh{n})\n^{\prime} \cdot \n$ is the first moment of the tumbling kernel, which measures the persistence after tumbling: $\alpha_1=0$ for complete reorientation, $\alpha_1=1$ if the orientation is totally preserved (no tumbling in practice), and $\alpha_1\approx0.33$ for \textit{E.\ coli}~\cite{BergBrown1972}. 
The linear set~\eqref{eqs.linearset} is solved by expanding each unknown function of the normalized CheY-P concentration in the Fokker-Planck eigenfunction basis as $\xi(X) = \sum_m \xi_m U_m(X)$, and subsequently applying the respective orthogonality properties (see Appendix~\ref{a:Fokker-Planck}). Following this procedure and considering the arrangements $\bdv{P} = (P_n)$, $\bdv{R} = (R_n)$, $\bdv{O} = (O_n)$, $\bdv{Q}=(Q_n)$, $\bdv{S} = (S_n)$ and $\bdv{T} = (T_n)$, yields to a closed matrix system
\begin{subequations}\label{eqs.linearset2}
\begin{align}
\left[\bdv{C}^{2}+ \left(\Omega \tau \right)^{2} \bdv{I}\right]\bdv{P}
    &=  \bdv{g},
&
\bdv{O}
    &= \frac{1}{\hat{\tau}}\bdv{C}\bdv{P},
&
\bdv{C}\bdv{S}
    &= \hat{\tau} \bdv{P},
\\
\left[\bdv{C}^{2}+ \left(\Omega \tau \right)^{2} \bdv{I}\right]\bdv{R}
    &= \bdv{h},
&
\bdv{Q}
    &= \frac{1}{\hat{\tau}}\bdv{C}\bdv{R},
&
\bdv{C}\bdv{T}
    &= \hat{\tau} \bdv{R}. \label{eqs.linearset2(23b)}
\end{align}
\end{subequations}
Here, $\hat\tau = \nu_0\tau$ is the dimensionless memory and $\bdv{C} = \left( c_{mn}\right)$ is an Hermitian and semidefinite negative matrix whose elements are of the form
\begin{align}
c_{mn} = \gamma_m \delta_{mn} + \hat\tau b_{mn} (1 - \alpha_1),
\end{align}
where $\gamma_m$ are the corresponding eigenvalues of the Fokker-Planck operator, and the matrix $b_{mn}$ is formed from the tumbling operator as
\begin{align}\label{eq.tumblingmatrix}
b_{mn} = \Omega_d \int_{-\infty}^{\infty} d X \phi^{-1} C(X) U_m(X) U_n(X).
\end{align}
The  source terms are given by $g_{n} = -\hat{\tau}^2 \delta_{n0}$ and $h_{n} = -\hat{\tau}^2 \int d{\n} \int d{X} \phi(X) u_{n}(X) E_1(X)$. Since $\bdv{C}$ is Hermitian, the vorticity merely introduces a dimensionless factor $\left(\Omega \tau \right)^2$ to the squared eigenvalues in $\bdv{C}^{2}$, without inducing any resonant behavior. Hence, once the model functions $A(X)$, $B(X)$, and $C(X)$ have been specified, the system can be solved directly, and $f^{(1)}$ becomes fully determined. 

\subsection{Hydrodynamic equation}
\label{sec:hydro}

The kinetic equation to second order in $\epsilon$ reads
\begin{multline}
\pdv{f^{(2)}}{t_{0}} + \pdv{f^{(1)}}{t_{1}} + \pdv{f^{(0)}}{t_{2}} + (\bdv{\Omega} \times \n) \cdot \nabla_{\n} f^{(2)} + V\n \cdot \nabla f^{(1)} = \\
\mathcal{L}_{0}[f^{(2)}] + \frac{\dot{l}}{\tau} \pdv{(Bf^{(1)})}{X}.
\end{multline}
The first two terms of the right-hand side of the equation vanish identically as the density does not depend on $t_{0}$ and $t_{1}$. Taking the density moment of the equation now yields
\begin{align}
\pdv{\rho}{t_{2}} + \nabla\cdot \bdv{J} = 0,
\end{align}
with the bacterial current $\bdv{J}$ given by
\begin{multline}  
\bdv{J}(\bdv{r}, t)
 = -D_{\|} \nabla \rho + \mu_{\|} \rho \nabla l - D_{\perp} \bdh{\Omega} \times \nabla \rho + \mu_{\perp}\rho \bdh{\Omega} \times \nabla l  \\ - D_{\Omega} \left( \bdh{\Omega} \cdot \nabla \rho \right) \bdh{\Omega} + \mu_{\Omega} \rho \left( \bdh{\Omega} \cdot \nabla l \right) \bdh{\Omega}, \label{eq.BacterialCurrent2}
\end{multline}
where Eq.~\eqref{eq.ansatz} for $f^{(1)}$ was used to evaluate Eq.~\eqref{eq.BacterialCurrent1}. This is the central result of this article, which expresses how bacterial transport at the Keller--Segel level is modified in the presence of rotations. The first two terms are the classical diffusive and mobility transport laws, parallel to the associated gradients, but four new terms appear. 
The transport law~\eqref{eq.BacterialCurrent2} should therefore be used in conditions where rotations are important, typically when $\Omega/\nu$ or $\Omega\tau$ are not negligible. In Sect.~\ref{sec:poisseulle} we exemplify its use for the case of the Poiseuille flow. It must be noted that the computed chemotactic current was obtained in the local reference frame of the fluid. When flows are present, as in the case of the Poiseuille configuration, the current in the laboratory frame is simply obtained adding $\rho \mathbf{u}$ to Eq.~\eqref{eq.BacterialCurrent2}, which depends not only on the local vorticity and gradient forces, but also on the velocity profile.

In Eq.~\eqref{eq.BacterialCurrent2}, $D_{\parallel}$ and $\mu_{\parallel}$ are the  diffusion and mobility coefficients parallel to the signals, while $D_{\perp}$ and $\mu_{\perp}$ are the diffusion and mobility coefficients perpendicular to those signals. We further define $D_{\Omega}$ and $\mu_{\Omega}$ as the diffusion and mobility coefficients along the rotation axis $\bdh{\Omega} = \bdv{\Omega}/\Omega$. Note that, the transport along $\bdh{\Omega}$ is relevant for 3D conditions only. The six transport coefficients are given in terms of the microscopic dynamics as
\begin{subequations}\label{eqs.coeffset}
\begin{align}
D_{\|} &= - \frac{V^{2}\Omega_{d}}{d \nu_{0}} \int d{X}\, O(X) = - \frac{V^{2}O_{0}}{d \nu_{0}}, \\
 \mu_{\|} &= \frac{ V^{2} \Omega_{d}}{d \nu_{0} \tau} \int d{X}\, Q(X) = \frac{ V^{2} Q_{0}}{d \hat{\tau}}, \\
 D_{\perp} &= -\frac{V^2 \Omega_{d}\Omega}{d\nu_0^2} \int d{X}\, P(X) = -\frac{V^2 \Omega P_{0}}{d\nu_0^2}, \\
 \mu_{\perp} &= \frac{V^2 \Omega_{d} \Omega}{d\nu_0^2 \tau} \int d{X}\, R(X) = \frac{V^2 \Omega R_{0}}{d \nu_0 \hat{\tau}}, \\ 
 D_{\Omega} &= - \frac{V^2 \Omega_{d} \Omega^2 }{d\nu_{0}^{3}} \int d{X}\, S(X) = - \frac{V^2  \Omega^2 S_{0}}{d\nu_0^3}, \\
 \mu_{\Omega} &= \frac{V^2 \Omega_d \Omega^{2} }{d\nu_0^3\tau} \int d{X} \, T(X) = \frac{V^2 \Omega^2 T_{0}}{d\nu_0^2 \hat{\tau}}. 
\end{align}
\end{subequations}

\subsection{Transport coefficients in the linear model}
\label{sec:transport}

To illustrate the features of the transport law \eqref{eq.BacterialCurrent2}, we consider the linear model, where explicit analytic of numerical expressions be obtained.
In this model, the matrix~\eqref{eq.tumblingmatrix} can be computed explicitly 
\begin{multline}
    b_{mn}(\lambda) =  \frac{1}{\sqrt{2\pi 2^{m+n} m! n!}} \\ \times \int_{-\infty}^{\infty} e^{\lambda X - X^2/2}H_m(X/\sqrt{2}) H_n(X/\sqrt{2}) d X \\ = e^{\lambda^2/2}\begin{bmatrix}
1 & \lambda & \cdots \\
\lambda & (1 + \lambda^{2}) & \cdots \\
\vdots & \vdots & \ddots 
\end{bmatrix},
\end{multline}
and the source term~\eqref{eqs.linearset2(23b)} selects only the first mode $h_n = -b\hat\tau^2 \delta_{1n}$. For this case, the resulting expressions of the transport coefficients, truncated the linear system to $N = 1$ terms and with totally isotropic tumbling $\alpha_1 = 0$, are 
\begin{widetext}
\begin{subequations} \label{eq.TransportExpanded}
\begin{align}
    D_{\parallel} &= \frac{\hat\tau^{2}e^{\lambda^{2}/2} V^{2} \Omega^{2} + V^{2} \nu_{0}^{2} e^{\lambda^{2}/2} \left[ \hat\tau^2 e^{\lambda^2} (\lambda^2 + 1) + \hat \tau e^{\lambda^2/2}(\lambda^2 + 2) + 1 \right]  }{ d \nu_{0} \Delta}, \\
    \mu_{\parallel} &= \frac{bV^{2}\nu_{0}^{2}\lambda e^{\lambda^{2}/2} \left( \hat\tau e^{\lambda^{2}} +  e^{\lambda^{2}/2} - \frac{\Omega^{2}\hat\tau}{\nu_0^2}\right) }{d \Delta}, \label{eq.coefParallel}\\
    D_{\perp} &=  \frac{\hat\tau^{2} V^{2}\Omega^{3} + \left[ \lambda^{2}\hat\tau^{2} e^{\lambda^{2}} +  \left(\hat\tau e^{\lambda^{2}/2} \left( \lambda^{2} + 1\right) + 1  \right)^2\right] V^{2}\nu_{0}^{2} \Omega }{d \nu_{0}^{2} \Delta},\\
    \mu_{\perp} &= \frac{b  V^{2}\nu_{0} \lambda  e^{\lambda^{2}/2} \left[ \hat\tau e^{\lambda^{2}/2} \left( \lambda^{2} + 2 \right) + 1\right] \Omega }{d \Delta},\\
    D_{\Omega} &= \frac{\hat\tau^{2} V^{2}\Omega^{4}}{d \nu_{0}^{3} \Delta^{\prime} \Delta} \left[ \hat\tau e^{\lambda^{2}/2} \left(\lambda^{2} + 1\right) + 1 \right] 
+ \frac{V^{2} \Omega^{2} }{ d \nu_{0} \Delta^{\prime} \Delta}  \Bigr[  \hat \tau^{2} e^{\lambda^{2}} \left( 3 \lambda^{4} + 8 \lambda^{2} + 3 \right)+ 3\hat \tau e^{\lambda^{2}/2} \left(\lambda^{2} + 1 \right) \nonumber\\ 
&\quad + \hat \tau^{3} e^{3\lambda^{2}/2}\left( (\lambda^{4} + 3\lambda^{2}) (\lambda^{2} + 2) + 1\right) + 1 \Bigr],\\
    \mu_{\Omega} &= \frac{V^{2}b\lambda \hat\tau^{2} e^{\lambda^{2}/2} \Omega^{4} +  V^{2} b\lambda \nu_{0}^{2} \Omega^{2}  \left[  \hat \tau e^{\lambda^{2}} (2\lambda^{2} + 3) +   e^{\lambda^{2}/2 } + \hat\tau^{2} e^{3\lambda^{2}/2} \left( \lambda^{4} + 4\lambda^{2} + 3\right)  \right]}{d \nu_{0}^{2}  \Delta^{\prime} \Delta},
        \end{align}
\end{subequations}
\end{widetext}
where the common denominators are $\Delta^{\prime} =\left(\hat\tau e^{\lambda^2/2} + 1\right)e^{\lambda^2/2}$, and 
\begin{multline}
    \Delta =  \frac{\hat\tau^{2}}{\nu_0^2}\Omega^{4} + \Omega^{2} + 2\hat\tau e^{\lambda^2/2} \left(\lambda^2 + 1 \right)  \Omega^2  \\ + \left(\lambda^{4} + 4\lambda^{2} + 2 \right)\hat\tau^{2}e^{\lambda^2}\Omega^{2} + \nu_0^2 e^{\lambda^2} \left( \hat\tau e^{\lambda^2/2} + 1\right)^2,
\end{multline}
which are manifestly positive for all $\lambda, \tau, \Omega$ (see the codes to obtain these expressions in the Supplementary Data~\cite{GitHubRespository}).

\begin{figure*}
    \includegraphics[width=2\columnwidth]{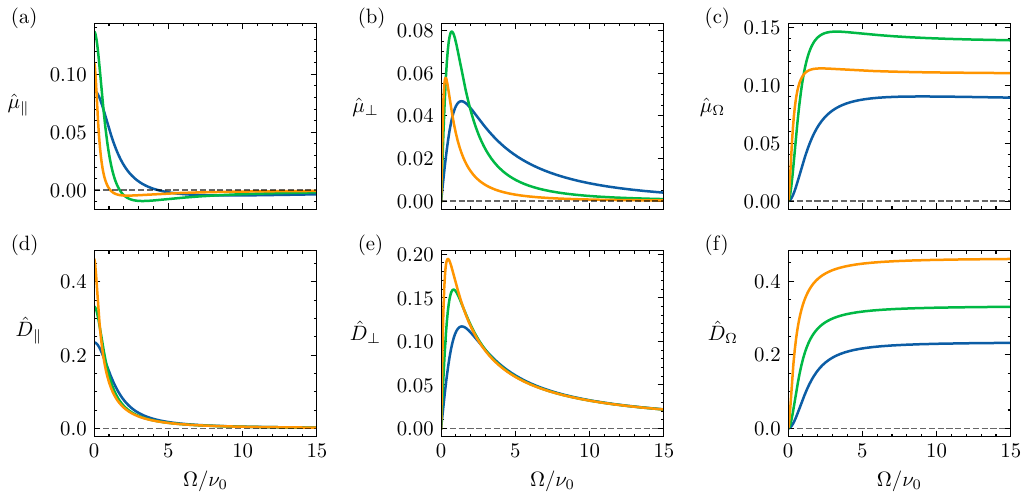}
    \caption{Transport coefficients~\eqref{eqs.coeffset} for the linear model with totally isotropic tumbling $(\alpha_{1} = 0)$ and $\lambda=1$ as functions of the dimensionless vorticity $\Omega/\nu_0$ for different memory regimes: short-memory $\hat\tau = 0.1$ (blue), moderate memory $\hat\tau = 1.0$ (green), and long memory $\hat\tau = 10.0$ (orange). Top: dimensionless chemotactic coefficients $\hat{\mu}_{\parallel} =  \hat\tau^{1/2} \mu_{\parallel}/(b V^2)$, $\hat{\mu}_{\perp} = \hat\tau^{1/2} \mu_{\perp}/(b V^2)$, $\hat{\mu}_{\Omega} =  \hat\tau^{1/2} \mu_{\parallel}/(b V^2)$, where the scaling factor $\hat\tau^{1/2}$ is chosen for convenience such that the rescaled mobilities have comparable values in the figure. Bottom: dimensionless diffusion coefficients $\hat{D}_{\parallel} = \nu_0 D_{\parallel}/ V^2$, $\hat{D}_{\perp} = \nu_0 D_{\perp}/ V^2$, $\hat{D}_{\Omega} = \nu_0 D_{\Omega}/ V^2$. The displayed plots were obtained by a numerical truncation of the linear set~\eqref{eqs.linearset2} at $N = 10$. See the Supplementary Data for the codes to produce the figures~\cite{GitHubRespository}.  }
\label{fig:TransportCoefficients}
\end{figure*}

Solving the system of equations~\eqref{eqs.linearset2} to higher-order terms improve and stabilize the behavior of the transport coefficients. Figure \ref{fig:TransportCoefficients} illustrates the behavior of the chemotactic mobilities and diffusion coefficients for three memory regimes truncated the linear system to $N = 10$ terms (see  Supplementary Data for the numerical codes~\cite{GitHubRespository}). Vorticity changes the standard chemotaxis of bacteria by inducing a phase lag between the sensing of the CheY-P protein concentration and the rectified motion in response to rotation.  This phenomenon gives rise to a transverse motion characterized by $\mu_{\perp}$, that is, a \textquotedblleft Hall chemotaxis effect\textquotedblright, a chiral analog to the Hall current. In regimes where rotation exceeds a memory-dependent threshold, vorticity ``dominates'' over chemotaxis, diverting the motion into a lateral drift that ultimately results in swimming against the chemical signal ($\mu_{\parallel} < 0$), as shown in Fig.  \ref{fig:TransportCoefficients}(a). The threshold is estimated by analyzing the sign of Eq.~\eqref{eq.coefParallel}, for which negative chemotaxis requires
\begin{align} \label{eq:threshold}
\left( \frac{\Omega}{\nu_0}\right)^2 >  e^{\lambda^2} + \frac{e^{\frac{\lambda^2}{2}} }{\hat{\tau}}.
\end{align}

In short-memory regimes, this threshold is large, whereas bacteria with moderate or long memory, such as \textit{E.\ coli}, are prone to swimming in the opposite direction relative to the chemical signal when subjected to such critical vorticities. Once vorticity far exceeds the memory-dependent threshold, rotation prevent a significant net displacement through R\&T, resulting in vanishing mobilities ($\mu_{\parallel}$, $\mu_{\perp}$), and diffusion coefficients ($D_{\parallel}$,$D_{\perp}$).

The possibility of negative chemotaxis in a shear flow was already anticipated within phenomenological R\&T models incorporating a delayed response~\cite{BearonPedley2000,LocseiPedley2009}, where a cell biasing its tumbling rate according to the orientation at the beginning of the run, rather than to the instantaneous one, reverses its drift above a sufficiently large shear. Equation~\eqref{eq:threshold} sharpens this picture in two respects. First, the threshold is obtained in closed form directly in terms of the biochemical parameters of the signaling pathway, the dimensionless methylation time $\hat\tau$ and the gain $\lambda$, rather than through a phenomenological delay, so that it can be evaluated for a given species from independently measured quantities~\cite{figueroa20203d}. Second, because the internal state $X$ obeys a full Fokker--Planck dynamics, the reversal emerges together with the fluctuations of the chemotactic gain, and is accompanied by modified diffusivities and a transverse response $\mu_\perp$ that is absent in drift-velocity calculations restricted to the direction of the gradient.

In three dimensions, for signals non-orthogonal to the vorticity axis, the mobility and diffusion coefficients along the rotation axis ($\mu_{\Omega}, D_{\Omega}$) increase and eventually saturate $\bigr[$see Figures \ref{fig:TransportCoefficients}(c) and \ref{fig:TransportCoefficients}(f)$\bigr]$. This diffusive behavior arises from the interplay between precession and tumbling: between tumbling events, the bacterial motion remains confined to single orbit, making tumbling the sole mechanism by which bacteria diffuse along the rotation axis until saturation is reached. A similar mechanism explains the behavior of the mobility coefficient $\mu_{\Omega}$. When the chemical gradient is not orthogonal to the rotation axis, bacteria transition between orbits through chemotaxis-driven tumbling events. As they enter orbits that intersect high-ligand-concentration regions, tumbling becomes less frequent and runs lengthen accordingly. However, the otherwise straight-line runs eventually curve due to rotation, sweeping the bacteria into regions of lower ligand concentration. As CheY-P levels rise in response to this drop in ligand concentration (considering chemoattractants), tumbling frequency increases, resetting the cycle. In high-rotational regimes, the period of the orbit shortens with $\tau_{\Omega} = 1/\lvert\Omega\rvert$, so bacteria are swept back toward the nearest high-ligand zone before straying far from it. Consequently, the mobility coefficient increases and eventually saturates. The estimated saturation values can be found by taking $\Omega \rightarrow \infty$ in Eqs.~\eqref{eq.TransportExpanded}, yielding to
\begin{subequations}
\begin{align}
&D_\Omega \big|_{\Omega\to \infty} = \frac{ V^{2}}{d \nu_{0} \Delta^{\prime} } \left[ \hat\tau e^{\lambda^{2}/2} \left(\lambda^{2} + 1\right) + 1 \right], \\
&\mu_\Omega \big|_{\Omega\to\infty} = \frac{V^{2} b\lambda  e^{\lambda^{2}/2}}{d \Delta^{\prime}}. 
\end{align}
\end{subequations}
In the limit $\lambda \rightarrow 0$, the mobility coefficients vanish, as expected, since chemotaxis requires a biased tumbling rate. The remaining transport coefficients reduce to the diffusions $D_{\parallel}\big|_{\lambda \to 0} = V^2/d\nu_0 (\Omega^2/\nu_0^2 + 1)$ and $D_{\perp}\big|_{\lambda \to 0} = (V^2 \Omega/\nu_0)/d\nu_0 (\Omega^2/\nu_0^2 + 1)$, which decay with vorticity as $\Omega/\nu_0$ and $\Omega^2/\nu_0^2$, respectively, and to the diffusion $D_{\Omega}\bigr|_{\lambda \to 0} = (V^2 \Omega^2/\nu_0^2)/d\nu_0 (\Omega^2/\nu_0^2 + 1)$, which saturates. 

In the absence of rotation ($\Omega \rightarrow 0$), only the transport coefficients parallel to the signals are non-zero:
\begin{align}
\mu_{\parallel}\big|_{\Omega \to 0} = \frac{V^2 b \lambda}{d \left( \hat\tau e^{\lambda^2/2} + 1 \right)}, 
\end{align}
and 
\begin{align}
D_{\parallel}\big|_{\Omega \to 0} = \frac{V^2 \left( \hat\tau(\lambda^2 + 1) + e^{-\lambda^2/2}\right)}{d\nu_0\left(\hat\tau e^{\lambda^2/2} + 1\right) },
\end{align}
which coincide with the purely chemotactic and diffusive results of Refs. \cite{MayoSoto1, MayoSoto2}, resulting in the classical Keller--Segel description.

\subsection{Hall angles}
\label{sec:hallangles}

\begin{figure}
        \centering
        \includegraphics[width=\columnwidth]{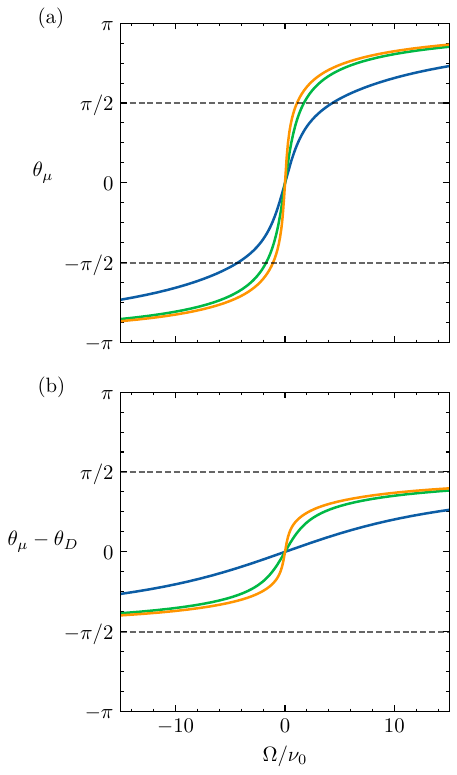}
    \caption{Hall angle $\theta_{\mu}$ (a) and difference $\theta_{\mu} - \theta_{D}$ (b) for the transport coefficients as a function of dimensionless rotation $\Omega/\nu_0$ for different memory regimes: short-memory $\hat\tau = 0.1$ (blue), moderate memory $\hat\tau = 1.0$ (green), and long memory $\hat\tau = 10.0$ (orange). The model parameters are those of Fig.~\ref{fig:TransportCoefficients}. 
    See the Supplementary Data for the codes to produce the figures~\cite{GitHubRespository}.}
    \label{fig:HallAngles}
\end{figure}

The transverse coefficients admit a compact geometrical reading in terms of Hall angles~\cite{Hall1879}, defined as the deflection of each current away from the direction of its conjugate driving field. In the plane orthogonal to $\hat{\bm\Omega}$, where both $\nabla\rho$ and $\nabla l$ are assumed to lie, we define the diffusive and chemotactic Hall angles as
\begin{equation}
\tan\theta_D = \frac{D_\perp}{D_\parallel},
\qquad
\tan\theta_\mu = \frac{\mu_\perp}{\mu_\parallel},
\label{eq:hallangles}
\end{equation}
which are shown in Fig.~\ref{fig:HallAngles}. 
These are pure numbers, independent of the swimming speed $V$, of the chemotactic coupling $b$, and of the normalization of the ligand gradient, which makes them the most robust observables of the theory: measuring them requires only the mean direction of the drift relative to the applied field, with no calibration of the chemotactic gain.

For the linear model, substitution of Eqs.~\eqref{eq.TransportExpanded} into~\eqref{eq:hallangles} yields, after cancellation of the common denominator $\Delta$,
\begin{align}
\tan\theta_\mu &= \frac{\Omega}{\nu_0}\,
\frac{\hat\tau e^{\lambda^2/2}\left(\lambda^2+2\right)+1}
{\hat\tau e^{\lambda^2}+e^{\lambda^2/2}-\hat\tau\,\Omega^2/\nu_0^2},
\label{eq:thetamu}
\end{align}
and an analogous, purely kinematic expression for $\tan\theta_D$. Although both angles measure a deflection produced by the same vorticity, their physical origins are distinct. The diffusive angle is generated by the precession of the director during a run: rotation makes the persistence tensor $\langle\hat{\bm n}(t)\hat{\bm n}(0)\rangle_0$ acquire an antisymmetric part, an effect that involves no signaling machinery and survives for a blind swimmer. Indeed, in the limit $\lambda\to0$ the mobilities vanish and Eq.~\eqref{eq:hallangles} reduces to
\begin{equation}
\tan\theta_D\big|_{\lambda=0} = \frac{\Omega}{\nu_0},
\label{eq:drude}
\end{equation}
the angle swept by rotation during a mean run. This is the exact analog of the Drude result $\tan\theta_H=\omega_c\tau_{\rm coll}$ for electronic transport~\cite{AshcroftMermin1976}, with the vorticity playing the role of the cyclotron frequency and the tumbling rate that of the collision rate, and it is in this precise sense that the transverse response constitutes a Hall effect rather than a loose analogy~\cite{Nagaosa2010}.

The chemotactic angle, in contrast, involves a second clock. A change in ligand concentration is transduced into a change of the tumbling rate only after the methylation time $\tau$, during which vorticity has already rotated the swimmer by an angle of order $\Omega\tau$. The tumbling modulation is therefore applied to an outdated direction, and the resulting bias is deflected accordingly. The two angles consequently separate only through memory: in the adiabatic limit $\hat\tau\to0$ both reduce to the same value,
\begin{equation}
\tan\theta_D\big|_{\hat\tau\to0}=\tan\theta_\mu\big|_{\hat\tau\to0}
=\frac{\Omega}{\nu_0}\,e^{-\lambda^2/2},
\end{equation}
so that the difference $\theta_\mu-\theta_D$ is a direct measure of the internal delay.

A further asymmetry between the two angles is worth emphasizing. Since $D_\parallel>0$ for all $\lambda$, $\hat\tau$, and $\Omega$, the diffusive angle is bounded, $\theta_D\in(0,\pi/2)$, approaching a right angle only asymptotically. The chemotactic angle is not: the denominator of Eq.~\eqref{eq:thetamu} vanishes precisely at the threshold~\eqref{eq:threshold}, so that $\theta_\mu=\pi/2$ there and $\theta_\mu>\pi/2$ beyond it. Negative chemotaxis is thus nothing but the Hall angle exceeding a right angle, the chemotactic current acquiring a component antiparallel to the gradient. 
Although not fully justified because bacterial diffusion  is an active process, the distinction in signs can be understood as having a thermodynamic origin: relaxation of a density gradient must be dissipative, and positivity of the entropy production forbids $D_\parallel<0$, whereas the ligand gradient is not the field conjugate to the bacterial density but an external signal to which the cell responds actively, so that no such constraint applies to $\mu_\parallel$. Diffusion cannot proceed uphill; chemotaxis can.  In this respect the effect is closer in spirit to the anomalous Hall effect \cite{Nagaosa2010}, where the transverse response originates in the internal structure of the system rather than in a Lorentz force acting on a conserved charge, than to the ordinary Hall effect of a free-electron gas. Finally, we stress that both angles are defined in the plane transverse to $\hat{\bm\Omega}$. The coefficients $D_\Omega$ and $\mu_\Omega$, which describe transport along the vorticity axis, lie outside this description and are not captured by any deflection angle.

\section{Green--Kubo Relations}
\label{sec:greenkubo}
In the previous section, we derived the transport coefficients considering the Chapman--Enskog procedure, which provides expressions for them in terms of the microscopic dynamics. Measuring these coefficients through the direct, driven approach requires the fabrication and maintenance of a controlled, stable chemical or density gradient (typically in a microfluidic device), the waiting for the system to reach a steady state, and the repetition of the protocol for several gradient strengths to confirm the linear-response regime -- a demanding procedure, especially for the Hall coefficients $D_\perp$, $\mu_\perp$, $D_\Omega$, and $\mu_\Omega$, which additionally require an independently controlled shear flow. 

Green--Kubo relations provide an alternative, microscopic route, that can be exploited to measure these coefficients. They state that a linear transport coefficient, $\Lambda_j$, can be written as the time integral of the autocorrelation function of the associated microscopic flux, evaluated in the \emph{unperturbed} equilibrium (or reference steady) state:
\begin{equation}
\Lambda_j = \int_0^{\infty} dt\, \langle j(t)\, j(0)\rangle_0 ,
\end{equation}
where $j$ is the microscopic current whose macroscopic average defines the transport process, and $\langle\cdot\rangle_0$ denotes an average over trajectories generated without any applied gradient. This identity was first obtained by Green \cite{Green1954} and Kubo \cite{Kubo1957} for the transport coefficients of simple fluids, and constitutes a special case of the fluctuation-dissipation theorem: the way a system spontaneously relaxes its own thermal or stochastic fluctuations at equilibrium fully determines its linear response to a weak external perturbation \cite{KuboBook,HansenMcDonald,evansStatisticalMechanicsNonequilibrium2008}. A systematic derivation of such relations from a projection-operator decomposition of the underlying dynamics --- separating slow, hydrodynamic variables from fast, rapidly relaxing ones --- was developed by Zwanzig \cite{Zwanzig1961} and Mori \cite{Mori1965}, and is the approach we adopt here. The Green--Kubo relation for the ordinary R\&T diffusivity $D_\parallel$ in the absence of shear is well established \cite{LovelyDahlquist1975}.  Also, the relations for the antisymmetric, or ``odd'', component of a diffusivity tensor have been established for chiral random motion
\cite{Hargus2021}, and analogous gradient-free estimators are by now available for the odd viscosity of chiral active fluids \cite{Avron1998,Han2021} and for the odd mobility of a tracer driven by an external force \cite{PoggioliLimmer2023}. In all of these, however, reorientation has no memory: the swimmer carries no internal degree of freedom, and the resulting odd transport coefficients depend on the chirality and the reorientation rate alone. Here, the tumbling rate is itself a functional of the internal state, so that memory enters into the diffusive sector through the coupling $\lambda$ between the CheY-P concentration and the tumbling rate. The effect is not a small correction: at fixed vorticity $\Omega=\nu_0/2$, $D_\perp$ grows by almost an order of magnitude between the different memory regimes and the diffusive Hall angle by a factor of four, both reducing to their memoryless counterparts only in the limit $\lambda\to0$, where the internal state decouples from the reorientation dynamics.  The chemotactic coefficients deviate even further for the classical description: $\mu_\perp$ and $\mu_\Omega$ are responses to a chemical field are modulated 
through that internal state, and their correlators are accordingly weighted by the chemotactic gain $E_1(X)$ evaluated along the trajectory. To our knowledge, neither the memory dependence of the odd diffusivity nor any gradient-free estimator of the chemotactic Hall coefficients has previously been reported. Such correlators are directly computable both in agent-based simulations of the microscopic model and, in principle, from single-cell tracking data in experiments where the internal chemotactic state can be inferred or calibrated~\cite{Berg2004}, for example, using FRET measurements of the kinase activity~\cite{keegstra2026spontaneous}.

This approach provides a threefold practical advantage over the driven measurement: (i) no external gradient needs to be imposed or controlled; (ii) all six coefficients, including the two Hall angles, are obtained from the same trajectories without re-equilibrating the system for each gradient value; and (iii) the correlator itself has a transparent microscopic interpretation --- the persistence of swimming direction conditioned on high instantaneous chemotactic gain --- which can be used to test qualitative predictions (e.g., that a state-independent tumbling rate forces $\mu_\parallel=0$) before undertaking more demanding driven measurements. These relations are analogous in spirit to Green--Kubo estimators already used to extract diffusivities and mobilities of active and driven particles from unbiased trajectories \cite{CatesTailleur2013,ElgetiReview}, extended here to the chemotactic and chiral sector of the transport problem.

\subsection{Derivation via the Zwanzig--Mori projection-operator formalism}
\label{sec:derivation}
To apply the Zwanzig--Mori formalism, we write the full dynamics
as
\begin{align} \label{eq:linboltzeq}
\partial_t f = \mathcal{L}_{\Omega} f + \mathcal{L}_{D} f + \mathcal{L}_{\mu} f,
\end{align}
where
\begin{align}
\mathcal{L}_{D} f &= - V \n \cdot \nabla f, \\
\mathcal{L}_{\mu} f &=\frac{V\n\cdot\nabla l}{\tau} \pdv{(Bf^{(1)})}{X}.
\end{align}
In Eq.~\eqref{eq:linboltzeq} we explicitly separate the evolution operator in absence of any spatial inhomogeneities,  $\mathcal{L}_{\Omega}$, from the  contributions that are linear in the gradients, $\mathcal{L}_{D}$ and $\mathcal{L}_{\mu}$,  which will be associated to the diffusive  and mobility responses, respectively.

The Zwanzig--Mori projector onto the hydrodynamic (density) subspace is defined as
\begin{equation} \label{eq:P_proyection}
\mathcal{P} g(\n,X) = \frac{\phi(X)}{\Omega_d}\int d\n\int dX\, g(\n,X),
\end{equation}
such that, precisely, for any distribution $f$, $\mathcal{P} =\rho\,\phi/\Omega_d$ is the local-equilibrium distribution, whose temporal evolution is given by the hydrodynamic density field.
The complementary projector is  $\mathcal{Q}=1-\mathcal{P}$, and it is direct to verify that $\mathcal{P}^2=\mathcal{P}$, $\mathcal{P}\mathcal{Q}=0$, and  $\mathcal{Q}^2=\mathcal{Q}$. 
Applying $\mathcal{P}$ to Eq.~\eqref{eq:linboltzeq} gives
\begin{align}
\partial_t \mathcal{P} f &= 
\mathcal{P} (\mathcal{L}_{\Omega}  + \mathcal{L}_{D}  + \mathcal{L}_{\mu} )
(\mathcal{P} f +\mathcal{Q} f)\\
&= \mathcal{P} \mathcal{L}_{D}\mathcal{Q} f, \label{eq:dtPf}
\end{align}
where in going from the first to the second line it is used that for any $f$, $\PP \mathcal{L}_\Omega f=0$, $\PP\mathcal{L}_D P f=0$, and $\PP\mathcal{L}_\mu f=0$ (see Appendix~\ref{app:projectors}). Using the definition of $\PP$, Eq.~\eqref{eq:dtPf} notably simplifies to
\begin{align}
\partial_t\rho=-\nabla\cdot \mathbf{J},
\end{align}
 with the current
 \begin{align} \label{eq:current}
 \mathbf{J}(\bdv{r},t) \equiv  V  \int d \n \int d X \n \mathcal{Q} f.
\end{align}

It remains then to  obtain an expression for $\mathcal{Q} f$. For that, the projector $\mathcal{Q}$ is applied to Eq.~\eqref{eq:linboltzeq}, resulting in
\begin{align}
\partial_t \mathcal{Q} f 
&=\mathcal{Q} \mathcal{L}_{\Omega} f +  \mathcal{Q} (\mathcal{L}_{D}  + \mathcal{L}_{\mu} ) (\mathcal{P} f +\mathcal{Q} f)\\
&= (\mathcal{L}_\Omega + \Q \mathcal{L}_D + \Q\mathcal{L}_\mu) \Q f + (\Q\mathcal{L}_D  + \Q \mathcal{L}_\mu) Pf, \label{eq:Qfinhomogeneous}
\end{align}
where it was used that $\mathcal{Q} \mathcal{L}_{\Omega}=\mathcal{L}_{\Omega}\mathcal{Q}$ (see Appendix~\ref{app:projectors}).
The solution of  Eq.~\eqref{eq:Qfinhomogeneous} is formally
\begin{align}\label{eq:Qf}
\begin{aligned}
\mathcal{Q} f(t)  =& 
\int^t_{-\infty} d s\,  e^{s (\mathcal{L}_\Omega + \Q \mathcal{L}_D + \Q \mathcal{L}_\mu)}(\Q\mathcal{L}_D + \Q\mathcal{L}_\mu) \PP f(t-s).
\end{aligned}
\end{align}

To obtain expressions for the diffusion and mobility transport coefficients, the current \eqref{eq:current} should be obtained up to first order in gradients. As $\mathcal{L}_{D}$ and $\mathcal{L}_{\mu}$ are already linear in gradients, it is sufficient to approximate the exponential by $e^{s \mathcal{L}_\Omega}$ in Eq.~\eqref{eq:Qf}, that is, the temporal evolution is given only by the gradient-free operator. Furthermore, for the hydrodynamic timescale, it is possible to perform a Markovian  approximation, resulting in 
\begin{align} \label{eq:Qf_final}
\mathcal{Q}f(t)\approx\int_0^\infty ds\, e^{\mathcal{L}_{\Omega} s}[S_I(t)+S_{II}(t)],
\end{align}
with the sources
\begin{align} 
S_I(t) &= \mathcal{Q} \mathcal{L}_D\mathcal{P}f = -\frac{V\phi}{\Omega_d} \n\cdot\nabla\rho(\bdv{r},t), \label{eq:si} \\
S_{II}(t) &= \mathcal{Q} \mathcal{L}_\mu \mathcal{P}f = -\frac{ V\phi E_1(X)}{\tau\Omega_d}\n \cdot\nabla l\rho(\bdv{r},t). \label{eq:sii}
\end{align}
Inserting this solution into $J_\alpha$, where $\alpha$ indicates the Cartesian component, and using the identity
\begin{align}
\int d\n&\int dX\;\hat{n}_\alpha\big[e^{\mathcal{L}_{\Omega} s}(\hat{n}_\beta g(X)\phi)\big] \notag\\
&= \Omega_d\langle\hat{n}_\alpha(s)\hat{n}_\beta(0)g(X(0))\rangle_0,
\end{align}
which expresses the forward propagation under $\mathcal{L}_\Omega$ as an equilibrium correlation function, the diffusive and chemotactic currents become
\begin{align}
J_\alpha^{\rm dif} &= -V^2\left[\int_0^\infty ds\, C_{\alpha\beta}(s)\right] \partial_\beta\rho, \\
J_\alpha^{\rm chem} &= -\frac{\rho V^2}{\tau}\left[\int_0^\infty ds\, M_{\alpha\beta}(s)\right] \partial_\beta l,
\end{align}
with $C_{\alpha\beta}(s)=\langle\hat{n}_\alpha(s)\hat{n}_\beta(0)\rangle_0$, $M_{\alpha\beta}(s)=\langle\hat{n}_\alpha(s)\hat{n}_\beta(0)E_1(X(0))\rangle_0$, and we used the Einstein summation convention of repeated Cartesian indices.

\subsection{Tensor decomposition and final relations}
 
Rotational covariance around the single available axial vector $\vor$ fixes the general form of $\int_0^\infty ds\,C_{\alpha\beta}(s)$ and $\int_0^\infty ds\,M_{\alpha\beta}(s)$ to be linear combinations of $\delta_{\alpha\beta}$, $\Omega_\alpha\Omega_\beta$, and the tensor $\varepsilon_{\alpha\beta\gamma}\Omega_\gamma$~\cite{Onsager1931,landauElectrodynamicsContinuousMedia1984}, where where $\varepsilon_{\alpha\beta\gamma}$ is the totally antisymmetric Levi--Civita tensor. Projecting onto the trace and onto the antisymmetric part, respectively, yields the six Green--Kubo relations quoted above in explicit form:
\begin{align}
D_\parallel &= \frac{V^2}{d}\int_0^\infty dt\,\langle\n(t)\cdot\n(0)\rangle_0, \label{eq:gk1} \\
D_\perp &= \frac{V^2}{2}\int_0^\infty dt\,\langle(\bdh{\Omega}\times\n(t))\cdot\n(0)\rangle_0, \label{eq:gk2}\\
D_{\Omega} &= V^2\int_0^\infty dt\,\langle(\bdh{\Omega}\cdot \n(t))(\bdh{\Omega} \cdot\n(0))\rangle_0-D_\parallel, \label{eq:gk3}\\
\mu_\parallel &= \frac{V^2}{d \tau }\int_0^\infty dt\,\langle\n(t)\cdot\n(0)\,E_1(X(0))\rangle_0, \\
\mu_\perp &= \frac{V^2}{2 \tau }\int_0^\infty dt\,\langle(\bdh{\Omega}\times\n(t))\cdot\n(0)\,E_1(X(0))\rangle_0,\\
\mu_{\Omega} &= \frac{V^2}{\tau }\int_0^\infty  dt\,\langle(\bdh{\Omega}\cdot \n(t))(\bdh{\Omega}\cdot\n(0)\,E_1(X(0))\rangle_0-\mu_\parallel. \label{eq:gk6}
\end{align}
Note that in Eqs.~\eqref{eq:gk1}-\eqref{eq:gk6} the correlation functions are obtained with $\mathcal{L}_\Omega$ acting as evolution operator. This means that these correlation functions are obtained in a homogeneous system in absence of density gradient and chemical signals, but in presence of the angular velocity.
The correlations for the diffusivities are between components of the velocity (or equivalently, the director) vector, which are directly accessible from experiments. The mobilities depend on the correlations of the velocity and a function of the CheY-P concentration. The latter is not a direct observable but the kinase activity, which can be measured using FRET~\cite{keegstra2026spontaneous}, can be used as a proxy.

As a consistency check, for the linear model $A(X)=X$, $B(X)=b$, $C(X)=e^{\lambda X}$, evaluating the coefficients, considering the identity  $\int_0^\infty e^{\mathcal{L}_{\Omega}s}\,ds=-\mathcal{L}_{\Omega}^{-1}$, along the reference dynamics reproduces the results of a Chapman--Enskog expansion in Hermite modes, confirming the equivalence between the projector approach and the direct kinetic-equation closure.

\subsection{Physical interpretation}

\label{sec: physicalInterpretation}
 
Each of the six coefficients admits a direct reading purely from the structure of its defining correlator, without reference to the underlying kinetic equation: it measures how long a specific microscopic property, evaluated at $t=0$, remains statistically predictive of the swimming direction at time $t$, integrated over all future times before tumbling erases the correlation.
 
$D_\parallel$ asks how long the swimming direction itself persists: $\langle\n(t)\cdot\n(0)\rangle_0$ decays purely through reorientation by tumbling, and its time integral is an effective persistence time converted into a diffusivity. $D_\perp$ asks the same question with $\n(0)$ compared not to $\n(t)$ directly but to its image rotated a quarter-turn 
about $\vor$; a nonzero result signals a coherent angular drift, surviving long enough, on average, to produce a net lateral flux. $\mu_\parallel$ replaces the bare persistence question with a conditional one: does an instantaneously favorable chemotactic state $E_1(X(0))$, arising from spontaneous CheY-P fluctuations, predict above-average persistence of the swimming direction that generated it? Its time integral is precisely how efficiently internal biochemical noise, once rectified by an external gradient, converts into net chemotactic drift. $\mu_\perp$ combines both effects, asking whether that same favorable chemotactic state predicts persistence of the \emph{rotated} component of the direction, coupling the biochemical bias to the geometric precession and producing a genuinely chemotactic Hall response.
 
$D_\Omega$ and $\mu_\Omega$ admit a sharp geometric reading absent from the other four: since $\hat{\vor}\times\n$ is by construction orthogonal to $\vor$, the vector $\hat{\vor}\cdot \n$ is exactly conserved under rotation alone, $\frac{d}{dt}(\hat{\vor}\cdot \n )\big|_{\rm rotation}=\hat{\vor}\cdot(\hat{\vor}\times\n)=0$. Consequently $\langle(\hat{\vor}\cdot\n(t))(\hat{\vor}\cdot\n(0))\rangle_0$ decays \emph{only} through tumbling, entirely insensitive to shear, in sharp contrast to $D_\parallel$, whose isotropic average mixes this shear-blind component with the shear-precessing ones transverse to $\vor$. $D_\Omega$ thus isolates the persistence of swimming memory specifically along the vorticity axis, uncontaminated by precession; the subtraction of $D_\parallel$ removes the isotropic contribution already common to all directions, leaving only the genuine anisotropy between transport along $\vor$ and transport in the plane transverse to it. $\mu_\Omega$ is the same statement conditioned on chemotactic gain, exactly as $\mu_\parallel$ is to $D_\parallel$: it measures whether biochemically favorable states predict persistence specifically along the axis that the shear itself cannot rotate away.

As for the parallel diffusivity, which can be computed in terms of the mean square displacement, it is also possible to write an analogous expression for $D_\Omega$. Defining the mean displacement tensor $\text{MSD}_{\alpha\beta}(t)\equiv \langle \Delta r_\alpha(t) \Delta r_\beta(t)\rangle$, with $\Delta r_\alpha(t)=r_\alpha(t)-r_\alpha(0)$, it follows (see Appendix~\ref{app:MSD})
\begin{align}
D_\parallel & = \frac{1}{2d}\lim_{t\to\infty} \frac{d\text{MSD}_{\alpha\alpha}(t)}{t}, \label{eq.msd1}\\
D_\Omega & = \frac{1}{4}\lim_{t\to\infty} \hat{\Omega}_\alpha \hat{\Omega}_\beta \frac{d\text{MSD}_{\alpha\beta}(t)}{t} - D_\parallel \label{eq.msd3}.
\end{align}
Obtaining these expressions is possible because the factors $V\n$ are total derivatives of an observable (the position in this case). For the mobilities, the factors $\n E_1$ do not correspond to total derivatives of any observable, making it impossible to perform this procedure. No expression for $D_\perp$ could be derives because it depends on the antisymmetric component of the velocity correlation tensor, which is not accessible from the mean displacement tensor (see Appendix~\ref{app:MSD}).

\section{Poiseuille flow}
\label{sec:poisseulle}
The most simple realization of flows with permanent shear conditions is the pressure-driven Poiseuille flow, which takes place in many natural conditions as indicated in the Introduction, but also can be accurately controlled and monitored in experiments using microfludic devices. Here, besides vorticity there is an imposed flow $\bdv{u}$, implying that the bacterial current in the laboratory frame (hereafter $\bdv{J}_{\text{lab}}$), is given by 
\begin{align}\label{eq.BacterialCurrentLab}
    \bdv{J}_{\text{lab}} =  \bdv{J} + \rho \bdv{u}, 
\end{align}
where $\bdv{J}$ is the bacterial current in the local reference frame of the fluid determined in Eq.~\eqref{eq.BacterialCurrent2}, which includes the diffusive and chemotactic fluxes. The previous results 
anticipate that in the Poiseuille geometry non trivial responses can appear and, for example, question whether the negative chemotactic mobility can overcome the imposed flow and result in upstream flows.

In this context, pressure-driven Poiseuille flow serves as the canonical, simple, yet effective representation of real microfluidic channels, where spatially varying shear gives rise to a phenomenologically rich interplay with active particles. In this section, we exploit this interplay by solving the bacterial flux equation for the Poiseuille flow to derive experimentally accessible observables.
   
\begin{figure}[t] 
        \centering
        \includegraphics[width=\columnwidth]{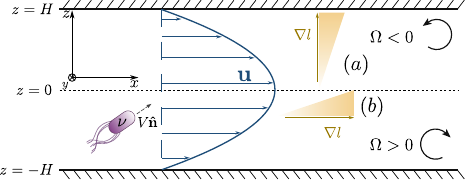}
    \caption{   
    Schematic of swimmers moving in a  planar Poiseuille profile, subject to uniform and stationary ligand gradients.  
    The imposed flow of Eq.~\eqref{eq:poiseuille_flow} has the parabolic profile shown in blue. 
    The associated vorticity [Eq.~\eqref{eq.vorticityPoiseuille}], vanishes on the centerline $z=0$ (dashed line) and reverses sign across it: with $\hat{\mathbf{y}}$ pointing into the page, swimmers rotate counterclockwise in the upper half of the channel ($\Omega<0$) and clockwise in the lower half ($\Omega>0$). 
        Bacteria swim with speed $V$ along the director $\hat{\mathbf{n}}$ and tumble at rate $\nu$ inside a channel bounded by impenetrable walls at $z=\pm H$, 
    where 
    Two orientations of the uniform ligand gradient are considered:(a)~$\nabla l\parallel\hat{\mathbf{z}}$, transverse
    to the flow, and (b)~$\nabla l\parallel\hat{\mathbf{x}}$, along it. The shaded wedges indicate the direction in which the ligand concentration increases.  }
    \label{fig:schemepoiseuille}
\end{figure}

\subsection{Model formulation for a rectangular microchannel}

We consider the Poiseuille geometry illustrated in Fig.~\ref{fig:schemepoiseuille}, where a bacterial suspension is confined in a microchannel subjected to a stationary planar Poiseuille flow along the $x$ axis under two imposed uniform chemical gradient configurations: (a) pointing from the bottom to the upper wall and pointing parallel to the flow. The channel walls are located a distance $H$ from the centerline along $z$, while the side walls (along $y$) are assumed to be sufficiently far apart that their effect can be neglected. In this geometry, the velocity profile is
\begin{align} \label{eq:poiseuille_flow}
\bdv{u} = u_{\text{max}}\left(1 - \frac{z^2}{H^2} \right) \bdh{x},
\end{align}
where $u_{\text{max}}$ is the maximum velocity reached at the centerline. A bacterium swimming in this system is exposed to an angular velocity
\begin{align}\label{eq.vorticityPoiseuille}
\bdv{\Omega} = \frac{1}{2} \nabla \times \bdv{u} =  -u_{\text{max}} \frac{z}{H^2} \bdh{y},
\end{align}
which is spatially inhomogeneous and reaches its maximum value at the walls and change sign at the centerline (see Fig.~\ref{fig:schemepoiseuille}). We further consider the limit of infinite dilution, so that hydrodynamic interactions can be neglected. Together with the translational invariance along the $x$ and $y$ directions, it is reasonable to assume that the steady-state spatial distribution of bacteria depends only on $z$, that is, $\rho(z)$, so that both the density and chemical signals gradients are orthogonal to the vorticity axis, namely, $\nabla \rho \perp \bdh{\Omega}$ and $\nabla l \perp \bdh{\Omega}$. The bacterial current in the laboratory frame then reads
\begin{multline}\label{eq.bacterialCurrentLab2}
    \bdv{J}_{\text{lab}}(z) = -D_{\parallel}(z) \nabla \rho + \mu_{\parallel}(z) \rho \nabla l \\ -D_{\perp}(z) \bdh{\Omega} \times \nabla \rho + \mu_{\perp}(z) \rho  \bdh{\Omega} \times \nabla l \\ + \rho u_{\text{max}}\left(1 - \frac{z^2}{H^2} \right) \bdh{x},
\end{multline}
where the transport coefficients depends on $z$ through the  magnitude of the angular velocity in Eq.~\eqref{eq.vorticityPoiseuille}. In this framework, the systems admits analytical steady-state solutions, obtained by imposing a vanishing normal-flux condition at the impenetrable channel walls
\begin{align}
\bdv{J}_{\text{lab}} \cdot \bdh{z} \bigr\rvert_{z = \pm H} = 0. 
\end{align}
Analysis of the relevant vorticity-dependent observables are therefore possible once an appropriate experiment set up is established. 

\subsection{Transverse signal: chemotactic Hall current} \label{sec.transversesignal}

We first present the solution and analysis of the transverse chemical signal configuration [case (a) in Fig.~\ref{fig:schemepoiseuille}, where $\nabla l = l'\bdh{z}$], in which case the current is
\begin{multline} \label{eq.BcaterialCurrentLab2}
\bdv{J}_{\text{lab}} =  \left[- D_{\parallel}(z) \pdv{\rho(z)}{z}+  l^{\prime} \mu_{\parallel}(z) \rho(z) \right]  \bdh{z} \\ +\biggr[ \rho(z) u_{\text{max}} \left(1 - \frac{z^{2}}{H^{2}} \right) + D_{\perp}(z)  \pdv{\rho(z)}{z} -l^{\prime}\mu_{\perp}(z) \rho(z)  \biggr] \bdh{x},
\end{multline}
The hydrodynamic equation $\nabla \cdot \bdv{J} = 0$ becomes
\begin{align}
- D_{\parallel}(z) \pdv{\rho(z)}{z} + l^{\prime}  \mu_{\parallel}(z) \rho(z) = J_{\text{lab}, z}(\pm H) = 0,
\end{align}
which states that the $z$ component of the laboratory bacterial current vanishes everywhere and the only significant contribution comes from the $x$ component. The solution to this ODE is
\begin{align} \label{eq.density}
\rho(z) = \rho_{0} \exp\left( l^{\prime} \int_{-H}^{z} \frac{\mu_{\parallel}(z^{\prime}) }{D_{\parallel}(z^{\prime}) } d{z^{\prime}}\right),
\end{align}
so that the laboratory bacterial current simplifies to
\begin{multline}\label{eq.BacterialCurrentLab2}
\bdv{J}_{\text{lab}}(z) = \rho(z)\biggr[ u_{\text{max}} \left(1 - \frac{z^{2}}{H^{2}} \right) + l^{\prime}  \frac{D_{\perp}(z) \mu_{\parallel}(z) }{D_{\parallel}(z) } \\ -l^{\prime}\mu_{\perp}(z)  \biggr]  \bdh{x}. 
\end{multline}

\begin{figure}[t] 
        \centering
    \includegraphics[width=\columnwidth]{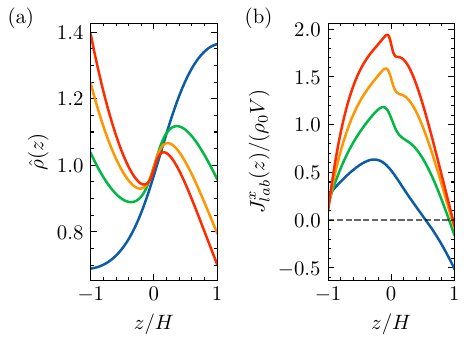}
    \caption{Dimensionless bacterial density $\hat{\rho} = 2H\rho /(\int \rho(z) d{z})$ (a) and dimensionless bacterial current (b) for a transverse chemical signal. Four configuration of the maximum flow velocities are shown: $u_{\text{max}} = \SI{10}{\micro\meter\per\second}$ (blue), $u_{\text{max}} = \SI{30}{\micro\meter\per\second}$ (green), $u_{\text{max}} = \SI{50}{\micro\meter\per\second}$ (orange), $u_{\text{max}} = \SI{70}{\micro\meter\per\second}$ (red). The model parameters are given in the text, with transport coefficients are obtained truncating the linear system to $N = 10$ terms.}
    \label{fig:PoiseuilleZsignal}
\end{figure}

Figure \ref{fig:PoiseuilleZsignal} shows the numerical solution for the bacterial density and the laboratory bacterial current for the case of linear model in a microchannel with a wall at $H = \SI{50}{\micro\meter}$ from the centerline. We utilize the experimental parameters of the linear model for \textit{E.\ coli}: $\tau = \SI{19}{\second}$, $\lambda = 1.62$, $V = \SI{27}{\micro\meter\per\second}$ and $\nu_0=\SI{0.22}{s^{-1}} $, determined in Ref. \cite{figueroa20203d}. The first moment of the tumbling kernel is also set to the known value of $\alpha_{1, E.\ coli} \approx 0.33$ \cite{BergBrown1972}. Additionally, we set the intensity o the ligand gradient to $bl'=1/(\SI{3}{\micro\meter\per\second})$. As the theory we present gives the linear response to gradients, changing the value of $l'$ rescales the profiles of $\rho$ and $\bdv{J}$, while keeping their functional forms.

The expected accumulation of bacteria at the upper wall due to the bias induced by the chemical gradient in the $z$-direction is only achieved for low flow rates. On the contrary, higher flow rates lead to a depletion of bacterial density at the wall relative to the global density, and a non-monotonous profile is achieved, where it is even possible that the maximum density takes place at $z=-H$ [see Fig. \ref{fig:PoiseuilleZsignal}(a)]. We define the critical flow velocity $u_{\text{crit}}$ as the one required for the bacterial density at the channel walls to match the initial global density $\rho_0$. Thus, the critical density is obtained by 
\begin{align}
I(u_{\text{crit}}) = \int_{-H}^{H} \frac{\mu_{\parallel}(z)}{D_{\parallel}(z)} d{z}=0,
\end{align}
which depends on the chemotactic model functions that define the transport coefficients. For the case of the linear model, the critical value is found to be $u_{\text{crit}} \approx \SI{27}{\micro\meter\per\second}$, as suggested by the green curve in Fig. \ref{fig:PoiseuilleZsignal}(a).
Near the critical flow velocity, the bacterial density profile develops a \textit{trough} (local minimum) and a \textit{crest} (local maxima) in the vicinity of the centerline. The positions of the local extrema are determined by setting the derivative of the bacterial density to zero, implying that the integrand in Eq.~\eqref{eq.density} must vanish, that is, ${\mu_{\parallel}}/{D_{\parallel}} = 0$. 
Since $D_{\parallel} > 0$ always, the local extrema are completely determined by imposing $\mu_{\parallel} = 0$. Eq.~\eqref{eq:threshold} provides the critical angular velocity for this condition, obtained for the linear case, with $\alpha_1 = 0$, and truncating at $N = 1$. Rewriting this condition in terms of the vertical position with the help of Eq.~\eqref{eq.vorticityPoiseuille} gives for the positions of the density extrema
\begin{align}
z_{\text{crit}} = \pm \frac{\nu_0 H^2}{u_{\text{max}}} \sqrt{e^{\lambda^2} + \frac{e^{\lambda^2/2}}{\hat\tau}}.
\end{align}
Extending this analysis numerically to $N = 10$ with the parameter set of Fig.~\ref{fig:PoiseuilleZsignal} shows that $\mu_\parallel$ vanishes at $\Omega/\nu_0 \approx 0.989$,  which reduces the critical positions in Eq.~\eqref{eq.vorticityPoiseuille} to $z_{\text{crit}} = \pm \nu_0 H^2/u_\text{max}$.



The nonmonotonous character of the profiles reinforce the existence of a phase lag between the sensing of the CheY-P protein concentration and the rectified motion in response to rotation. The presence of a local maximum near the centerline arises precisely because the vorticity is zero there; consequently, the contributions of the chemotactic current at that point are purely parallel to the chemical signal ($D_{\parallel}, \mu_{\parallel}$). Hence, when bacteria near the centerline perform a run in the favorable direction, their mobility is continuously reversed by the vorticity, resulting in the formation of a local maximum near the centerline, rather than at the upper wall, once a critical flow velocity ($u_{\text{crit}}$) is exceeded. This picture is further confirmed by the laboratory-frame current behavior shown in Figure \ref{fig:PoiseuilleZsignal}(b). While the stationary current is primarily shaped by the Poiseuille flow profile, a notable modification occurs near the upper wall: as bacteria swim toward the boundary along the chemical gradient, the magnitude of the vorticity increases, reaching its maximum at the wall. Along this trajectory, the local vorticity induces counterclockwise rotation (see scheme in Fig. \ref{fig:schemepoiseuille}), deflecting the bacteria toward the negative $x$ direction and thus producing a negative bacterial flux at the upper wall. 

While we previously anticipated transport contributions perpendicular to signal gradients ($D_{\perp}, \mu_{\perp}$) by analogy with Hall currents, this system provides a concrete observable to test such a chemotaxis Hall effect under various flow velocity magnitudes.

\subsection{Parallel signal: wall accumulation and upstream swimming}

\begin{figure}[t] 
        \centering
    \includegraphics[width=\columnwidth]{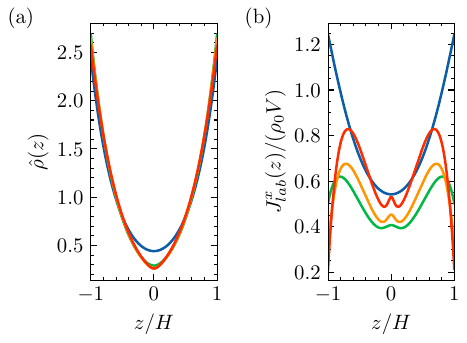}
    \caption{Dimensionless bacterial density $\hat{\rho} = 2H\rho /(\int \rho(z) d{z})$ (a) and dimensionless bacterial current (b) for a chemical signal along the flow direction. The model parameters, flow velocities, and color coding are the same as those in  Fig.~\ref{fig:PoiseuilleZsignal}, except for the ligand gradient intensity, which was set to $bl'=1/(\SI{1.2}{\micro\meter\per\second})$. }
    \label{fig:PoiseuilleXsignal}
\end{figure}

For a uniform chemical signal increasing along the flow direction [see Fig. \ref{fig:schemepoiseuille}, case (b)], the solution of the hydrodynamic equations is analogous to that presented above. In this case, the bacterial density is readily obtained by replacing $\mu_{\parallel} \rightarrow \mu_{\perp}$ in Eq.~\eqref{eq.density}
    \begin{align} \label{eq.density-parallel}
        \rho(z) = \rho_0 \exp\left( l' \int_{-H}^{z} \frac{\mu_{\perp}(z')}{D_{\parallel}(z')} d z' \right),
    \end{align}
 while the laboratory-frame current can be determined by replacing $\mu_{\perp} \rightarrow -\mu_{\parallel}$ and $\mu_{\parallel} \rightarrow \mu_{\perp}$ in Eq. \eqref{eq.BacterialCurrentLab2}
 \begin{multline} \label{eq.BacterialCurrentLabX}
     \bdv{J}_{\text{lab}}(z) = \rho(z) \biggr[    u_{\text{max}} \left(1 - \frac{z^{2}}{H^{2}} \right) + l^{\prime}  \frac{D_{\perp}(z) \mu_{\perp}(z) }{D_{\parallel}(z) } \\ +l^{\prime}\mu_{\parallel}(z)  \biggr]  \bdh{x}.
 \end{multline}
Figure \ref{fig:PoiseuilleXsignal} shows the numerical solutions for these fields. As expected, the density profile is symmetric with respect to the centerline.
Eq.~\eqref{eq.density-parallel} shows that the formation of the non-uniform density profile is due to the transverse mobility being non null. As both  $\mu_\perp$ and $D_\parallel$ are positive (see Fig.~\ref{fig:TransportCoefficients}), bacteria accumulate near both channel walls, phenomenon that has been previously observed in experiments and simulations of swimmers considering the effects of the elongated body~\cite{RusconiStocker2014}.
This accumulation adds up to the hydrodynamic attraction to surfaces, which has been reported for pusher swimmers~\cite{berke2008hydrodynamic, ezhilan2015transport}. 
The plot for the current shows that two major peaks form once a critical flow velocity $u_{\text{crit}} \approx \SI{18}{\micro\meter\per\second}$ is reached; below this threshold, the dominant contribution comes from bacteria accumulated near the walls swimming up the chemical gradient. Notably, the laboratory-frame current remains positive for all intensities of the ligand gradient considered, suggesting that, the effect of the change of sign in $\mu_\parallel$ is not sufficient to induce upstream swimming.  

\begin{figure}[ht] 
        \centering
    \includegraphics[width=\columnwidth]{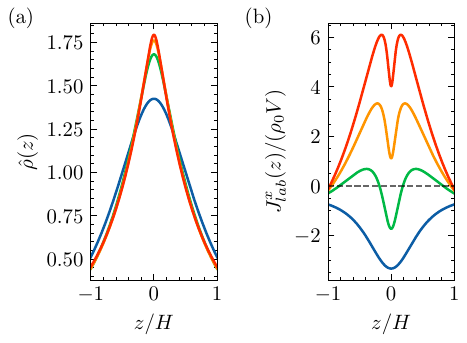}
    \caption{
    Dimensionless bacterial density $\hat{\rho} = 2H\rho /(\int \rho(z) d{z})$ (a) and dimensionless bacterial current (b) for a chemical signal directed upstream. The model parameters, flow velocities, and color coding are the same as those in  Fig.~\ref{fig:PoiseuilleZsignal}, except for the ligand gradient intensity, which was set to $bl'=1/(\SI{2}{\micro\meter\per\second})$. }
    \label{fig:PoiseuilleXsignalALT}
\end{figure}

Reversing the chemical gradient to point upstream ($l' \rightarrow - l'$, equivalent to considering a chemorepellant, for which $b< 0$) shift bacterial accumulation from the wall to the channel center, as depicted in Fig. \ref{fig:PoiseuilleXsignalALT}(a). Here, vorticity drives bacteria swimming along the gradient away from the boundaries, forming the density peak at the centerline. The laboratory-frame current in Fig. \ref{fig:PoiseuilleXsignalALT}(b) shows that at low flow velocities (less than $u_{\text{max}, 1} \approx \SI{24}{\micro\meter\per\second}$), chemotaxis dominates over advection, resulting in an entirely negative current. In contrast, at high flow rates (greater than $u_{\text{max}, 2} \approx \SI{42}{\micro\meter\per\second}$), the Poiseuille profile becomes dominant. In either case, a negative current persists near both walls across all regimes, indicating that bacteria near boundaries remain capable of swimming upstream. Within a flow velocity interval $\left[u_{\text{max}, 1}, u_{\text{max},2}\right]$, chemotaxis competes with advection, giving rise to coexisting regions of positive and negative current. For the case of $u_{\text{max}} = \SI{30}{\micro\meter\per\second}$, corresponding to green curve in Fig. \ref{fig:PoiseuilleXsignalALT}(b), the current changes sign at $z/H = \pm 0.18$ and $z/H = \pm 0.82$. 
   
Bacterial upstream swimming is a prominent phenomenon observed in narrow channels under various flow regimes \cite{hill2007hydrodynamic}. Experimental studies shows that \textit{E.\ coli} can invade confined channels over macroscopic distances, reaching up $\SI{15}{\milli\meter}$ within minutes, for a substantial range of flow rates \cite{figueroa2020coli}. In this context, results from the rotating kinetic theory suggest that chemotaxis could induce novel transport phenomena, where regions of vorticity-assisted mobility facilitate bacteria contamination during upstream swimming.


\section{Discussion}
\label{sec:discussion}

In summary, we showed that the interplay between the time delay induced by methylation and reorientation induced by rotation generates a phase lag in the rectification response of bacteria, giving rise to a transverse chemotactic current (analogous to the Hall effect) and a current directed along the axis of rotation (precession orbits), in addition to the expected parallel current. Analog currents appear also in the diffusive transport in response to bacterial inhomogeneities. The application of the derived transport laws to the Poiseuille flow result in highly non-trivial effects, being the most notable a reversed chemotactic accumulation.

Using a kinetic theory approach, we derive expressions for all transport coefficients explicitly in terms of the microscopic models. The methodology is detailed enough to be applied to other theoretical models for bacterial transport. Complementarily, we provide Green--Kubo expressions to obtain the transport coefficients directly from bacterial trajectories, either obtained numerically or from experiments.

Based on the derived transport coefficients, we demonstrate the existence of a memory-dependent threshold beyond which rotation induces swimming against the chemical signal. By further introducing the Hall angles  and identifying the analogue of the Drude cyclotron result, we show that this Hall chemotaxis effect is not a loose analogy but a robust phenomenon for chemotactic bacteria.

Previous models have studied the rotational dynamics of bacteria under various configurations, but without accounting for memory effects and adaptive processes. For instance, \textcite{martens2012probability} investigated the rotational dynamics of bacteria near surfaces, showing that rotation hinders surface diffusion, in agreement with our result for $D_{\parallel}\big|_{\lambda \to 0}$. They also they predicted an off-diagonal (transverse) diffusion component via a Green-Kubo relation, corresponding to our $D_{\perp}\big|_{\lambda \to 0}$. However, as we show in Sect. \ref{sec:transport}, these diffusion coefficients correspond to the limiting case of the truncated transport coefficients in the memoryless limit. Only when memory effects are incorporated into the R\&T dynamics, is it possible to construct the complete, precise chemotactic Hall analogue and uncover the physical interpretation of the generalized mobility $(\mu_{\parallel}, \mu_{\perp}, \mu_{\Omega})$ and diffusion $(D_{\parallel}, D_{\perp}, D_{\Omega})$ coefficients. 


In the analysis, it was assumed that the directors change solely through tumbling and the induced rotation, thereby neglecting both rotational diffusion and hydrodynamics effects associated with particle shape or the interaction with interfaces. Including rotational diffusion introduces a subdominant process to chemotaxis of R\&T bacteria \cite{figueroa20203d} and can therefore be neglected. Modeling elongated swimmers requires incorporating the full Jeffery--Bretherton dynamics to account for strain-flows \cite{Saintillan2018}. Although we expect that the transport laws we derived will remain unchanged, the transport coefficients will certainly depend on the body shape and may account for the observed bacterial density profiles in Poiseuille flows~\cite{RusconiStocker2014}. 
The reorientation and the consequent surface trapping by hydrodynamic interactions needs a devoted detailed study, as transport along the surfaces~\cite{figueroa2020coli,Perez2024,Pietrangeli2025} must be analyzed together with the chemotactic and diffusion currents described in this article. Finally, bacterial rheotaxis~\cite{hill2007hydrodynamic, MarcosBacterialRheotaxis2012, mathijssen2019oscillatory, jing2020chirality}
induced by the chirality of their bodies will couple with the phenomenon described in this article, needing a detailed analysis, which is left for future work.

Chemotaxis is a fundamental bacterial adaptation, and its machinery, in which chemosensory arrays and cytosolic signaling cascade control the flagellar motor, is among the most elaborate navigation systems in biology. Why, then, are such tuned navigator so readily biased by the vorticity typical of their habitats? When flow-induced reorientation occurs on timescales comparable to or shorter than the methylation dependent threshold, the response of the cytosolic signaling loses  its efficacy in directing mobility. As our result from Poiseuille flow conditions demonstrates, this restricts effective chemotactic rectification to low shear-regimes. Although complementary mechanisms may assists in coping this constraints, they are unlikely to eliminate them completely: mechanosensing primarily governs surface sensing and adhesion \cite{dufrene2020mechanomicrobiology}, whereas rheotaxis largely emerges passively from flagellar chirality and near-surface hydrodynamics effects \cite{mathijssen2019oscillatory}. This suggest successful colonization in flowing environments may relies not only in individual navigation accuracy, but also on population-level strategies such as collective motion and biofilms formation, as well as long-term adaptive mechanisms involving changes in MCPs methylation state and phenotypic plasticity. Further investigation is needed to elucidate how bacteria achieve efficient chemotaxis in high vorticity conditions. 



\begin{acknowledgments}
This research was supported by the Fondecyt Grant No.~1260942. M.\ M. acknowledges the support of Grant No.~PID2024-156257NB-C21, funded by MICIU/AEI/10.13039/501100011033 and by ``ERDF/EU'', and Grant No. PID2021-126348NB-I00, funded by MCIN/AEI/10.13039/501100011033  and by ``ERDF/EU''.

\end{acknowledgments}

\appendix

\section{Fokker-Planck basis}
\label{a:Fokker-Planck}

To solve the linear equations~\eqref{eqs.linearset} it is convenient to obtain the eigenvalues of the Fokker-Planck operator
\begin{align}
\mathcal{F}[U_{n}] = - \frac{\gamma_{n}}{\tau} U_{n},
\end{align}
which satisfy $0 = \gamma_{0} < \gamma_{1} < \gamma_{2} \dots$ and the eigenfunctions $U_{n} = u_{n}(X) \phi(X)$, where
\begin{align}
\phi(X) = \phi_{0} \frac{e^{\Phi(X)}}{\Omega_{d}},
\end{align}
is the stationary distribution of Eq.~\eqref{eq:fokker-planck}, with
\begin{align}
\Phi(X) = - \int^{X} d{X^{\prime}} A(X^{\prime}).
\end{align}
Here $\Omega_d$ represents the surface area of the $d$-dimensional unit sphere, while $\phi_0$ is a normalization constant, such that $u_{0} = 1$ and $\int d{\bdh{n}} \int d{X} \phi(X) u_{n}(X) u_{p} (X) = \delta_{np}$. Hence, any function of the normalized CheY-P protein $\xi(X)$ can be expanded in the Fokker-Planck basis as $\xi(X) = \sum_m \xi_m U_m$. In the case of the lineal model, $\gamma_{n} = n$, $\phi = e^{-X^{2}/2}/ (\Omega_d \sqrt{2\pi})$ and $u_{n}(X) = H_{n}(X/\sqrt{2})/\sqrt{2^{n} n!}$, where $H_n(x)$ the Hermite polynomials applied to physics $\left[ \text{such that } H_{0}(x) = 1, H_{1}(x) = 2x, \dots\right]$.

\section{Properties of the projector operators}
\label{app:projectors}
Several properties of the projector operators are obtained by direct application of their definition. (a) In
\begin{align}
\PP \mathcal{L}_\Omega f &= \frac{\phi}{\Omega_d} \int d\n \int dX \left\{-\nabla_{\n}\cdot \left[(\bdv{\Omega} \times \n)f\right] + \mathcal{T}[f] + \mathcal{F}[f] \right\}, \label{app.PLomega}
\end{align}
the first and third terms vanish identically by the integration of a total derivative in $\n$ and $X$, respectively, and the second term vanishes because of mass conservation. As a result, $\PP \mathcal{L}_\Omega$ vanishes identically. (b) $P\mathcal{L}_D \PP f$ vanishes as well because $Pf$ is an isotropic function, implying that $\mathcal{L}_D \PP f$ is proportional to $\n$, which when $P$ is applied again gives a vanishing integral. (c) The term $\PP \mathcal{L}_\mu f$ also vanishes, in this case because $\mathcal{L}_\mu f$ is a total derivative in $X$, which is later integrated when $\PP$ is applied. 

To show that
$\mathcal{Q}$ and $\mathcal{L}_{\Omega}$ commute , we first write $\mathcal{Q} \mathcal{L}_{\Omega}f = \mathcal{Q} \mathcal{L}_{\Omega} \mathcal{Q} f  + \mathcal{Q} \mathcal{L}_{\Omega}\mathcal{P} f=\mathcal{Q} \mathcal{L}_{\Omega} \mathcal{Q} f$, where for the second equality we used (a). Using $\mathcal{Q}=1-\mathcal{P}$, we expand
\begin{align}
\mathcal{Q} \mathcal{L}_{\Omega}   \mathcal{Q} f &=  \mathcal{L}_{\Omega} f - \mathcal{P} \mathcal{L}_{\Omega} f-  \mathcal{L}_{\Omega} \mathcal{P} f + \mathcal{P} \mathcal{L}_{\Omega}   \mathcal{P} f. \label{app.QLQ}
\end{align}
Here, the second and fourth terms on the right hand side vanish using (a). The third term vanishes because $\mathcal{P} f$ produces an equilibrium solution over  which the action of the evolution operator $\mathcal{L}_{\Omega}$ is null. This results that only the first term in the right hand side of Eq.~\eqref{app.QLQ} is retained. Finally, applying $\mathcal{Q}$ on both sides shows the commutation.

\section{Relation with the mean square tensor}\label{app:MSD}
Expressing the displacements as time integrals of the velocity, the mean displacement tensor is
\begin{align}
\text{MSD}_{\alpha\beta}(t) = \int_0^t ds_1 \int_0^t ds_2 C_{\alpha\beta}(s_1-s_2),
\end{align}
where the velocity correlation tensor is $C_{\alpha\beta}(s) =\langle V_\alpha(s) V_\beta(0)\rangle$. Note by chirality, this tensor is not symmetric nor even, but rather satisfies $C_{\alpha\beta}(-s)=C_{\beta\alpha}(s)$. With this,
\begin{align}
\frac{d\text{MSD}_{\alpha\beta}(t)}{dt} &= \int_0^t ds_2 C_{\alpha\beta}(t-s_2)+ \int_0^t ds_1 C_{\alpha\beta}(s_1-t)\nonumber \\
&=\int_0^t ds C_{\alpha\beta}(s)+ \int_0^t ds C_{\alpha\beta}(-s)\nonumber\\
&=\int_0^t ds \left[C_{\alpha\beta}(s)+ C_{\beta\alpha}(s)\right].
\end{align}
Substituting this result into Eqs.~\eqref{eq:gk1} and \eqref{eq:gk3} gives Eqs.~\eqref{eq.msd1} and \eqref{eq.msd3}, respectively, and show why $D_\perp$ cannot be obtained in this way.



\bibliography{Chemotaxis}

\end{document}